\documentclass[11pt]{article}

\usepackage[T1]{fontenc}
\usepackage[utf8]{inputenc}
\usepackage{lmodern}
\usepackage{amsmath,amssymb,amsthm,mathtools,bm}
\usepackage{geometry}
\usepackage{microtype}
\usepackage{needspace}
\usepackage{booktabs}
\usepackage{graphicx,xcolor}
\usepackage{enumitem}
\usepackage{float}
\usepackage{cite}
\usepackage{authblk}
\usepackage{hyperref}

\hypersetup{colorlinks=true,linkcolor=blue,citecolor=blue,urlcolor=blue}

\newtheorem{theorem}{Theorem}[section]
\newtheorem{lemma}[theorem]{Lemma}
\newtheorem{proposition}[theorem]{Proposition}
\newtheorem{corollary}[theorem]{Corollary}
\newtheorem{remark}[theorem]{Remark}

\newcommand{\SEP}{\operatorname{SEP}}
\newcommand{\PPT}{\operatorname{PPT}}

\newcommand{\Tr}{\operatorname{Tr}}
\newcommand{\id}{\mathbb I}
\newcommand{\Ct}{C_{\mathrm{opt}}}
\newcommand{\Cn}{C_{\mathrm N}}

\title{\textbf{Exact Precision Limits in Two-Parameter Quantum Estimation via the Peres--Horodecki Criterion}}

\DeclareRobustCommand{\AuthorEmailNote}[2]{%
  \setcounter{footnote}{\numexpr#1-1\relax}\thanks{#2}}
\author[1]{Jianchao Zhang\AuthorEmailNote{2}{Email:
  \href{mailto:jianchaozhang@cuhk.edu.cn}{jianchaozhang@cuhk.edu.cn}.}}
\author[1,2,3]{Masahito Hayashi\AuthorEmailNote{1}{Corresponding author. Email:
  \href{mailto:hmasahito@cuhk.edu.cn}{hmasahito@cuhk.edu.cn}.}}
\affil[1]{School of Data Science, The Chinese University of Hong Kong, Shenzhen,
  Longgang District, Shenzhen 518172, China.}
\affil[2]{International Quantum Academy, Futian District, Shenzhen 518048, China.}
\affil[3]{Graduate School of Mathematics, Nagoya University, Furo-cho,
  Chikusa-ku, Nagoya 464-8602, Japan.}
\date{December 29, 2026}
\allowdisplaybreaks[1]
\begin{document}
\maketitle

\begin{abstract}
For two-parameter quantum models, we prove that the Nagaoka bound
equals the infimum of the weighted risk over locally unbiased strategies
whenever the reference state and the two linearly independent tangent
operators share an orthogonal decomposition into blocks of dimension
at most three. This holds for every positive definite weight and any
rank of the reference state. It covers qubits, qutrits and two identical copies
of a qubit. In every dimension above three, some full-rank models
exhibit a strict gap even at identity weight.
Combining the two real estimates into one complex estimate puts both
optimizations on the same moment matrix. They differ only in requiring
separability or positivity under partial transpose, so the
Peres--Horodecki criterion applies block by block.
Finite outcomes suffice to approach the infimum at any rank. At full
rank, we construct an optimal strategy with finitely many outcomes. For a full-rank
qutrit, five rank-one effects suffice, and some models require five
outcomes even with unrestricted effect ranks.
For two copies of a qubit with real local data in a common basis,
we derive an inequality characterizing when a closed formula gives the
optimal risk. The minimum number of outcomes is five when the inequality
is strict and four when its two sides are equal. If it fails, a polynomial
system determines the risk, and a projective measurement with at most
four outcomes attains it.
\end{abstract}

\section{Introduction}
\label{sec:intro}

For a single parameter with a nonzero tangent, measuring the symmetric
logarithmic derivative (SLD) at the reference point attains the SLD
Cram\'er--Rao bound with a locally unbiased estimator
\cite{Helstrom1976,Holevo2011,BraunsteinCaves1994}.
In multiparameter quantum sensing \cite{Degen2017,Szczykulska2016},
the spectral measurements of two SLDs can be incompatible
\cite{Ragy2016}. The resulting precision tradeoffs arise in quantum
imaging \cite{Albarelli2020} and more generally in multiparameter
estimation \cite{Demkowicz2020,Kull2020}.

\emph{When is the Nagaoka bound the exact precision limit?}
For a finite-dimensional system and a real symmetric positive definite
weight matrix, we define the optimal weighted risk as the infimum of
the weighted mean-square error over locally unbiased strategies with
finite risk.

The Nagaoka bound is tight if it equals this infimum. A separate
question is whether any measurement and estimator attain the infimum.

For a joint measurement with finitely many outcomes, let $X_j$ be the Hermitian
operator obtained by weighting each measurement effect by the estimate
of parameter $j$ and summing over outcomes, for $j=1,2$. These
first moments can fail to commute. Take the reference point as the
origin and let $\rho$ be the reference state. For a locally unbiased
strategy at identity weight, Nagaoka~\cite{NagaokaCR1989,Nagaoka1989}
bounded the sum of the mean-square errors from below by
\[
 \Tr[\rho(X_1^2+X_2^2)]
 +\|\sqrt\rho\,i[X_1,X_2]\sqrt\rho\|_1,
\]
where $\|\cdot\|_1$ denotes the trace norm. Taking the infimum over
Hermitian pairs satisfying the local unbiasedness conditions in
Section~\ref{subsec:local-model} gives the Nagaoka bound.
This bound and its weighted version apply to a fixed system,
which may consist of several copies. For regular i.i.d.\ models,
collective measurements asymptotically attain the Holevo bound
\cite{Demkowicz2020,FujiwaraYamagata2023}.

The two tangent operators are the first derivatives of the density
operator at the reference point. Proposition~\ref{prop:feasibility}
shows that a locally unbiased strategy with finite risk exists exactly
when these operators are linearly independent over $\mathbb R$.
We assume this independence throughout our discussion of two-parameter
precision limits.
For a full-rank qubit, measurements with finitely many outcomes are
known to attain the Nagaoka bound \cite{Nagaoka1991,Yung2024}.
Gill and Massar~\cite{GillMassar2000} characterized the Fisher
information attainable by separate measurements on qubits.
Studies have addressed two-qubit probes under noisy channels
\cite{ConlonTwoQubit2023} and implemented theoretically optimal collective measurements
on two qubit copies for specific models of noncommuting rotations
\cite{ConlonCollective2023}.
Conlon et al.~\cite{ConlonExtended2025} reported a four-dimensional
counterexample to universal tightness.

The paper~\cite{HayashiJoint1999} extended Nagaoka's bound on simultaneous
measurements to several observables. Conlon et al.~\cite{Conlon2021}
gave a semidefinite program for the Nagaoka--Hayashi (NH) bound, which
reduces to the Nagaoka bound for two parameters.
In the conic framework of the paper \cite{HayashiOuyang2023},
the real auxiliary index has one normalization coordinate and one
coordinate per estimated parameter. The optimal weighted risk is given by
optimization over a separable cone and the NH bound by a
semidefinite program. For full-rank i.i.d.\ models, Schur--Weyl
reduction preserves the two values separately \cite{ZhangHayashiSW2026}.

For two parameters, the real formulation uses three auxiliary
coordinates. Yuen and Lax studied non-Hermitian observables
\cite{YuenLax1973}, and Mu\~noz et al.~\cite{Munoz2022} developed
an estimation theory for complex parameters. Here the parameters
remain real. After absorbing the weight into the coordinates, we
combine the two estimates into one complex number. Together with
the normalization coordinate, it gives a moment matrix on
$\mathbb C^2\otimes\mathcal H$. This reduces the auxiliary dimension
from three to two while leaving the physical space $\mathcal H$ unchanged.

The optimal weighted risk is the infimum over separable moment matrices.
The Nagaoka bound is the infimum over positive matrices with positive
partial transpose (PPT). Both programs have the same objective,
normalization and constraints on local unbiasedness.
The Peres--Horodecki criterion identifies the two cones in
$2\otimes2$ and $2\otimes3$ dimensions \cite{Peres1996,Horodecki1996}.

Theorem~\ref{thm:block} shows why two
identical copies of a qubit have a tight Nagaoka bound even though
tightness can fail in dimension four. The reference state and both
tangents split into a three-dimensional triplet and a one-dimensional
singlet. More generally, any common orthogonal decomposition into
blocks of dimension at most three suffices, at any rank and any
positive definite weight. Removing the off-diagonal blocks preserves
the objective and all affine constraints, so the criterion applies
within each block. A qubit or qutrit needs only one block.

\Needspace{3\baselineskip}
For the example of Conlon et al.~\cite{ConlonExtended2025}, we give a
direct proof of a strict gap between the infima. Embedding the model
and mixing it with the maximally mixed state gives full-rank examples
with a strict gap at identity weight in every dimension at least four.
Thus three is the largest total dimension with a universal guarantee.

For any two-parameter model with independent tangents, the infimum of the weighted
risk is the same over general measurable outcome spaces and over finite
outcome spaces, even when the reference state is rank deficient.
For a full-rank reference state, Yamagata bounds the number of outcomes
and uses compactness to show that a strategy with finitely many outcomes
attains the infimum \cite[App.~C of the arXiv version]{YamagataSupport2026}.
The same appendix gives a rank-deficient qutrit example with a finite
infimum that no strategy with finitely many outcomes attains.
Under full rank, our cone proof
reconstructs the measurement and estimator directly from an optimal
separable moment matrix and realizes its optimal second moment exactly.
For a full-rank qutrit, Corollary~\ref{cor:nagaoka-attainability}
shows that at most five rank-one effects suffice for every positive
definite weight. The example in Appendix~\ref{app:attainment} shows
that some models require five outcomes even if the effects may have
arbitrary rank.

For two copies of the real qubit family on the open Bloch disk,
Yamagata~\cite[Sec.~4]{YamagataSupport2026} showed that nine outcomes
suffice for every positive definite weight and noted that no analytic
expression for the optimal risk was known.
We determine the risk and construct an optimal measurement for every
positive definite weight under the local assumption that the reference
state and both tangents are real in a common basis.
The inequality in Eq.~\eqref{eq:closed-condition} characterizes
when the closed formula $B_r(W)$ gives the optimal risk.
If the inequality fails, Eq.~\eqref{eq:weighted-polynomial-system}
determines the risk. For diagonal weights the evaluation reduces
to a single variable above a critical radius.

Theorem~\ref{thm:real-qubit-optimal-measurement} shows that the
inequality in Eq.~\eqref{eq:closed-condition} also determines when
five outcomes are necessary. The minimum is five when the inequality
is strict and four when its two sides are equal. If equality holds
or the inequality fails, a projective measurement with at most four
outcomes suffices.

Sections~\ref{sec:complex} and~\ref{sec:complex-cones} develop the
complex representation and cone formulations. Section~\ref{sec:block}
proves tightness under the block condition, establishes attainment with finitely
many outcomes at full rank, and describes the Lean verification of
Theorem~\ref{thm:block}.
Section~\ref{sec:applications} evaluates the two-copy Nagaoka bound for
real qubits and constructs attaining measurements.
Section~\ref{sec:discussion} discusses the results.
Appendix~\ref{app:dimension-four-gap} proves the gap in dimension four
and extends it to full-rank models in every dimension at least four.

\section{Complex Formulation of Two-Parameter Quantum Estimation}
\label{sec:complex}

We consider the joint estimation of two real parameters on a given
quantum system. Both estimates must use the same measurement outcome,
even if the measurement is chosen at random. This requirement makes
measurement incompatibility relevant to the precision tradeoff.
We optimize the measurement and the two-component estimator jointly.
We first specify
the local statistical data, the conditions for estimating both
parameters, and the criterion for comparing their precisions. We then
relate this measurement optimization to the Nagaoka bound and develop
a common complex representation.

\subsection{Local model, local unbiasedness and finite-outcome reduction}
\label{subsec:local-model}

Let \(\Theta\subset\mathbb R^2\) be an open parameter domain, and let \(\theta_0\in\Theta\) be the reference point. By shifting the parameter and estimator coordinates, we take \(\theta_0=0\). We consider a finite-dimensional Hilbert space \(\mathcal H\), write \(d=\dim\mathcal H\), and take a quantum statistical model \(\{\rho_\theta:\theta\in\Theta\}\) that is differentiable at \(\theta=0\). Write
\begin{equation}
\rho:=\rho_0,\qquad
D_a:=\left.\frac{\partial\rho_\theta}{\partial\theta_a}\right|_{\theta=0},
\qquad a=1,2.
\label{eq:rho-D}
\end{equation}
Thus \(\rho\succeq0\), \(\operatorname{Tr}\rho=1\), and \(D_a=D_a^\dagger\) with \(\operatorname{Tr}D_a=0\). Differentiability means
\[
\rho_\theta=\rho+\theta_1D_1+\theta_2D_2+o(\|\theta\|)
\]
in any matrix norm. We do not assume that \(\rho\) is full rank.
The reference state determines the probabilities of measurement
outcomes at the estimation point, whereas the two tangent operators
determine their first-order changes along the two parameter directions.
We refer to $\rho,D_1,D_2$ as the local data.

To describe a common measurement without restricting its possible
records in advance, let \((\Omega,\mathcal F)\) be a measurable space and let
\[
M:\mathcal F\longrightarrow\mathcal L(\mathcal H)_+
\]
be a positive operator-valued measure (POVM), countably additive in the weak operator topology, with \(M(\Omega)=\id_d\). Define the finite positive measure \(\mu_0\) and the finite signed tangent measures \(\mu_b\) by
\begin{equation}
\mu_0(E):=\operatorname{Tr}[\rho M(E)],\qquad
\mu_b(E):=\operatorname{Tr}[D_bM(E)].
\label{eq:tangent-measures}
\end{equation}
For each event \(E\), \(\mu_0(E)\) is its probability at the reference
point and \(\mu_b(E)\) is the derivative at that point of its probability
in direction \(b\).

An estimator is a measurable function \(\hat\theta:\Omega\to\mathbb R^2\):
both components use the same outcome \(x\). To evaluate the tradeoff
between their precisions, choose a real symmetric positive definite
weight matrix \(W=W^{\mathsf T}\succ0\). The local quadratic risk of the
measurement--estimator pair is
\begin{equation}
R_W(M,\hat\theta):=
\int_\Omega\hat\theta(x)^{\mathsf T}W\hat\theta(x)\,d\mu_0(x).
\label{eq:general-risk}
\end{equation}
Since \(W\succ0\), a strategy has finite risk if and only if
\(\hat\theta_j\in L^2(\mu_0)\) for \(j=1,2\).

A strategy with finite risk is locally unbiased if it satisfies
\begin{equation}
\int_\Omega\hat\theta_j\,d\mu_0=0,
\qquad
\int_\Omega\hat\theta_j\,d\mu_b=\delta_{bj},
\quad b,j=1,2.
\label{eq:tangent-LU}
\end{equation}
Lemma~\ref{lem:tangent-density} shows that \(\mu_b\ll\mu_0\)
and that its Radon--Nikodym derivative belongs to
\(L^2(\mu_0)\). Thus the integrals exist whenever the risk is finite.
The first equation in
Eq.~\eqref{eq:tangent-LU} centers each estimator component at the
reference point; the second requires unit response to its own
parameter direction and zero response to the other direction, in the
sense of the tangent integrals. Both components must meet these
requirements for the same POVM. For a locally unbiased strategy,
let \(V\) be the covariance matrix of \(\hat\theta\) under \(\mu_0\).
Then \(R_W(M,\hat\theta)=\Tr(WV)\): diagonal weights assign relative
importance to the two variances, while general weights also account
for their covariance.

Equation~\eqref{eq:tangent-LU} uses only the reference and tangent
measures. To compare it with the usual conditions on the estimator's
mean and its derivatives, let \(\tau(E)=\Tr M(E)\), so
\(\tau(\Omega)=d\). If both components of \(\hat\theta\) belong to
\(L^1(\tau)\), the operator integrals are bounded and the two
formulations agree. This holds for any strategy with finitely many
outcomes and for any strategy with finite risk at a reference state
of full rank.

At a singular reference state, finite risk alone does not guarantee
that the mean exists nearby. An effect supported on \(\ker\rho\)
has zero probability at the reference point but may have positive
probability nearby. Appendix~\ref{app:mean-derivatives} proves the
equivalence under the integrability condition and uses such an effect
to construct a counterexample, including a locally unbiased version
when the tangents are independent.

Let \(\mathcal L_{\mathrm{gen}}\) denote the strategies with finite risk satisfying
Eq.~\eqref{eq:tangent-LU} on arbitrary measurable outcome spaces.
The optimal weighted risk is
\begin{equation}
C_{\mathrm{opt}}(W):=
\inf_{(M,\hat\theta)\in\mathcal L_{\mathrm{gen}}}
R_W(M,\hat\theta).
\label{eq:tight-general-definition}
\end{equation}
Write \(C_{\mathrm{opt}}^{\mathrm{fin}}(W)\) for the same infimum
restricted to strategies with finitely many outcomes.

The moment matrix of the four-outcome strategy constructed below
provides a starting point of finite cost for the compactness argument in
Appendix~\ref{app:attainment}.

\begin{proposition}[Existence of a locally unbiased strategy]
\label{prop:feasibility}
A locally unbiased strategy with finite risk exists if and only if \(D_1,D_2\)
are linearly independent over \(\mathbb R\). In that case four outcomes suffice.
\end{proposition}
\begin{proof}
If \(c_1D_1+c_2D_2=0\) for real \(c_1,c_2\), the response equations in Eq.~\eqref{eq:tangent-LU} imply \(c_a=0\) for each \(a\). Thus linear independence over the reals is necessary.

Conversely, suppose \(D_1,D_2\) are linearly independent over the reals. The Hilbert--Schmidt Gram matrix
\[
H_{ab}:=\operatorname{Tr}(D_aD_b)
\]
is positive definite. To distinguish the two tangent directions,
we construct Hermitian operators dual to \(D_1,D_2\) under the
trace pairing:
\[
A_j:=\sum_{c=1}^2(H^{-1})_{cj}D_c,
\qquad \operatorname{Tr}(D_bA_j)=\delta_{bj}.
\]
To construct the measurement, perturb the identity in each dual
operator direction with opposite signs. Choose \(\varepsilon>0\)
small enough that \(\varepsilon\|A_j\|_\infty\leq1\) for both \(j\).
The four effects
\[
M_{j,s}:=\frac14(\id_d+s\varepsilon A_j),
\qquad j=1,2,\quad s\in\{+1,-1\},
\]
are then positive semidefinite. The opposite perturbations cancel, so
the four effects sum to \(\id_d\). With \(r_j:=\operatorname{Tr}(\rho A_j)\), they satisfy
\[
\operatorname{Tr}(\rho M_{j,s})=\frac14(1+s\varepsilon r_j),
\qquad
\operatorname{Tr}(D_bM_{j,s})=\frac{s\varepsilon}{4}\delta_{bj}.
\]
As a function on the four outcomes, \(f_a(j,s)=(2s/\varepsilon)\delta_{aj}\)
has response \(\delta_{ab}\) in tangent direction \(b\), by the second
trace identity. Its reference mean is \(r_a\), by the first identity.
Subtracting that mean preserves the tangent response since
\(\sum_{j,s}\Tr(D_bM_{j,s})=\Tr(D_b)=0\). The centered estimator is
\[
\hat\theta_a(j,s):=\frac{2s}{\varepsilon}\delta_{aj}-r_a.
\]

Thus the four-outcome strategy is locally unbiased and has finite risk.
\end{proof}

Lemma~\ref{lem:finite-approx} shows that strategies with finitely many outcomes
can approximate the risk of any strategy in \(\mathcal L_{\mathrm{gen}}\) while
preserving local unbiasedness. Hence
\begin{equation}
C_{\mathrm{opt}}(W)=C_{\mathrm{opt}}^{\mathrm{fin}}(W).
\label{eq:general-finite-equality}
\end{equation}
This equality lets us work with finite sums throughout the moment
formulation. Whether a finite strategy attains the infimum is a
separate question, addressed in Section~\ref{subsec:finite-outcome-attainment}.

For two parameters, Yamagata's theorem on support size
\cite[Theorem~3]{YamagataSupport2026} further implies that at most
\(d^2+2\) outcomes suffice to approach the infimum, even for singular
\(\rho\). Appendix~\ref{app:finite-fisher} gives the argument.
Randomized realizations of continuous POVMs by finite measurements
\cite{ChiribellaDArianoSchlingemann2007} can still involve a continuous
random choice. Here the entire strategy has finitely many outcomes.

\subsection{Weight reduction and complex moment matrix}
\label{sec:weight}

By Eq.~\eqref{eq:general-finite-equality}, we may restrict the
optimization to strategies with finitely many outcomes without assuming
full rank or attainment. We now examine how a common measurement
constrains the risk when its two first moments do not commute.
This leads to an operator lower bound on
the optimal weighted risk and motivates the complex representation.

For a strategy with finitely many outcomes, define the Hermitian first moments
\[
X_a:=\sum_x\hat\theta_a(x)M_x,\qquad a=1,2.
\]
For finite outcomes, the conditions for local unbiasedness in
Eq.~\eqref{eq:tangent-LU} become
\[
\Tr(\rho X_a)=0,\qquad
\Tr(D_bX_a)=\delta_{ba}.
\]
Thus the first moments encode the constraints on local unbiasedness,
but do not by themselves specify the measurement or its risk. To see
what restrictions the common POVM imposes on the risk, first take
\(W=I_2\). Define the sum of the second moments and the two Hermitian
operators
\[
B_0:=\sum_x\bigl(\hat\theta_1(x)^2+\hat\theta_2(x)^2\bigr)M_x,
\qquad S_0:=X_1^2+X_2^2,\qquad K_0:=i[X_1,X_2].
\]
The risk at identity weight is \(\Tr(\rho B_0)\). For each outcome set
\(\Delta_a(x)=\hat\theta_a(x)\id_d-X_a\). Since each \(M_x\) is
positive semidefinite, both choices of sign give
\[
\begin{aligned}
0&\preceq\sum_x(\Delta_1(x)\pm i\Delta_2(x))^\dagger
 M_x(\Delta_1(x)\pm i\Delta_2(x))\\
 &=B_0-S_0\mp K_0.
\end{aligned}
\]
The equality follows by expanding the products and using
\(\sum_xM_x=\id_d\) and \(\sum_x\hat\theta_a(x)M_x=X_a\).
Hence \(B_0-S_0\succeq\pm K_0\). This simultaneous pair of
inequalities is a necessary condition on the second moment of a
common measurement; the commutator distinguishes the two restrictions.

Congruence by \(\sqrt\rho\) yields
\(\sqrt\rho(B_0-S_0)\sqrt\rho\succeq\pm J\), where
\(J=\sqrt\rho K_0\sqrt\rho\). Taking the trace with $+J$ on
the nonnegative spectral subspace of $J$ and with $-J$ on its
negative spectral subspace gives
\[
R_{I_2}(M,\hat\theta)\geq\Tr(\rho S_0)+\|J\|_1,
\qquad \|A\|_1:=\Tr\sqrt{A^\dagger A}.
\]
Here \(\|\cdot\|_1\) is the trace norm. No inverse of \(\rho\) is
used, so the argument also applies to rank-deficient states.
For a fixed pair of commuting first moments satisfying the trace
conditions, their joint spectral measurement realizes the pair with
\(B_0=S_0\). For noncommuting first moments the two inequalities
still apply; noncommutativity does not rule out realization by a
common POVM, and the resulting norm can vanish for a rank-deficient
state.

For a general positive definite weight, choose a real invertible
matrix \(G\) such that
\begin{equation}
W=G^{\mathsf T}G.
\label{eq:W-G}
\end{equation}
The pointwise cost is then \(\|G\hat\theta\|_2^2\).
The components of \(G\hat\theta\) have first moments
\(\sum_aG_{ja}X_a\), whose commutator is \((\det G)[X_1,X_2]\).
Since \(|\det G|=\sqrt{\det W}\), applying the same argument
gives the objective below. Retaining the trace conditions
while allowing all Hermitian pairs as variables gives a lower bound
on the measurement optimization; the finite-outcome reduction
extends it to the original optimal weighted risk.

\Needspace{6\baselineskip}
The weighted two-parameter Nagaoka bound \cite{NagaokaCR1989} is
\[
\Cn(W)=\inf_{X_1,X_2}\left\{
\Tr\!\left[\rho\sum_{a,b=1}^2W_{ab}X_aX_b\right]
+\sqrt{\det W}\,\left\|\sqrt\rho\,i[X_1,X_2]\sqrt\rho\right\|_1
\right\},
\]
where the variables \(X_1,X_2\) are Hermitian operators satisfying
\(\Tr(\rho X_a)=0\) and \(\Tr(D_bX_a)=\delta_{ba}\).
They need not be specified through a POVM. The quadratic operator
\(\sum_{a,b}W_{ab}X_aX_b\) is Hermitian because \(W\) is real
symmetric and the \(X_a\) are Hermitian; hence its trace against
\(\rho\) is real. The commutator contribution is also real and
nonnegative.
The first moments are optimized under the affine constraints,
rather than prescribed by the SLDs discussed in the Introduction.
For comparison, omitting the commutator term gives the SLD
Cram\'er--Rao bound: the remaining quadratic expression is minimized by
combining the SLDs with the inverse SLD information matrix.
The commutator term is a contribution to the lower bound, not in
general the actual loss of precision due to measurement incompatibility.

To express both second-moment inequalities using a single complex
operator, use the same \(G\) to define the whitened coordinates,
estimator, tangents and first moments
\begin{equation}
\phi=G\theta,\qquad
\hat\phi=G\hat\theta,\qquad
E_j=\sum_a(G^{-1})_{aj}D_a,\qquad
X'_j=\sum_aG_{ja}X_a.
\label{eq:whitening}
\end{equation}
Here \(E_j=\partial\rho/\partial\phi_j\) at the reference point.
The transformed first moments satisfy
\[
\Tr(\rho X'_k)=0,\qquad
\Tr(E_jX'_k)
=\sum_{a,b}(G^{-1})_{aj}G_{kb}\Tr(D_aX_b)
=\delta_{jk}.
\]
Moreover, pointwise in the outcome,
\[
\hat\phi^{\mathsf T}\hat\phi
=\hat\theta^{\mathsf T}G^{\mathsf T}G\hat\theta
=\hat\theta^{\mathsf T}W\hat\theta.
\]
Thus whitening preserves the conditions for local unbiasedness and
transforms the weighted risk into the risk at identity weight.
Appendix~\ref{app:whitening} shows how the quadratic and commutator
terms of the Nagaoka objective transform under the same change of
coordinates.

Combine the two whitened real coordinates and their estimates by setting
\begin{equation}
w=\phi_1+i\phi_2,\qquad
\eta(x)=\hat\phi_1(x)+i\hat\phi_2(x),\qquad
C=\sum_x\eta(x)M_x=X'_1+iX'_2.
\label{eq:complex-parameter}
\end{equation}
The two parameters remain real. Sidhu et al.~\cite{Sidhu2021} used
\(X_1+iX_2\) in their analysis of the two-parameter Holevo bound.
Here we include both \(C\) and the second moment \(B\) in the
matrix of Eq.~\eqref{eq:Y-main}.

The Wirtinger tangent operators for the whitened coordinate are
\begin{equation}
E_w=\frac{E_1-iE_2}{2},\qquad
E_{\bar w}=\frac{E_1+iE_2}{2}=E_w^\dagger.
\label{eq:Wirtinger-E}
\end{equation}
For the whitened tangents \(E_1,E_2\) and first moments \(X'_1,X'_2\),
the real equations for local unbiasedness are equivalent to
\begin{equation}
\Tr(\rho C)=0,\qquad
\Tr(E_wC)=1,\qquad
\Tr(E_{\bar w}C)=0.
\label{eq:complex-affine}
\end{equation}
No holomorphicity assumption on the state model is made; both
Wirtinger conditions are essential. The algebraic equivalence is
proved for arbitrary pairs of Hermitian tangents and first moments
in Appendix~\ref{app:real-complex}.

Define the whitened second-moment operator
\begin{equation}
B:=\sum_x|\eta(x)|^2M_x.
\label{eq:B-def}
\end{equation}
The original weighted quadratic cost is exactly
\begin{equation}
\sum_x\hat\theta(x)^{\mathsf T}W\hat\theta(x)
  \Tr(\rho M_x)
=\sum_x|\eta(x)|^2\Tr(\rho M_x)
=\Tr(\rho B).
\label{eq:complex-cost}
\end{equation}
The normalized complex moment matrix is
\begin{equation}
Y(C,B):=\begin{pmatrix}\id_d&C\\ C^\dagger&B\end{pmatrix}.
\label{eq:Y-main}
\end{equation}
The matrix acts on \(\mathbb C^2\otimes\mathcal H\); the two-dimensional factor
indexes the moment blocks and is a mathematical auxiliary space,
not an additional physical probe or ancilla required by the measurement.
The first moments are encoded in \(C\), while \(B\) determines
the whitened quadratic cost. The operator
\(C=X'_1+iX'_2\) need not be normal. In particular,
\begin{equation}
C^\dagger C-CC^\dagger=2i[X'_1,X'_2],
\label{eq:normality}
\end{equation}
so \(C\) is normal if and only if \(X'_1\) and \(X'_2\) commute.
The two restrictions on the whitened second moment derived above can
now be written as \(B\succeq C^\dagger C\) and
\(B\succeq CC^\dagger\), since the two products equal the sum of
squares of the whitened first moments plus and minus their Hermitian
commutator \(i[X'_1,X'_2]\), respectively. The commutator term in the
Nagaoka objective is thus encoded by the nonnormality of \(C\).

\section{Cone Formulations of the Optimal Risk and the Nagaoka Bound}
\label{sec:complex-cones}

For a finite strategy, each outcome contributes a positive rank-one
matrix on the auxiliary factor tensored with its POVM effect.
Hence the moment matrix~\eqref{eq:Y-main} is separable. The converse
needed for optimization is weaker than exact reconstruction. From a
separable matrix satisfying the affine constraints we need only recover the same first moments
at no greater cost.

For the Nagaoka bound, the two necessary inequalities in
Section~\ref{sec:weight} are the Schur complement conditions for
positivity of the moment matrix and its partial transpose. We show
that at fixed first moments the infimum over second moments subject
to these two inequalities is exactly the Nagaoka objective.

Let \(\mathsf H_+^n\) be the cone of positive semidefinite Hermitian \(n\times n\) matrices. On \(\mathbb C^2\otimes\mathcal H\), define
\begin{align}
\SEP(2,d)&:=\left\{\sum_{k=1}^{N} A_k\otimes Q_k:
N<\infty,\ A_k\in\mathsf H_+^2,\ Q_k\in\mathsf H_+^d\right\},\label{eq:SEP-def}\\
\PPT(2,d)&:=\left\{Y\in\mathsf H_+^{2d}:Y^{\Gamma_1}\succeq0\right\},\label{eq:PPT-def}
\end{align}
where \(\Gamma_1\) denotes partial transposition on the auxiliary
subsystem. The cone \(\SEP(2,d)\) consists of finite sums of tensor
products of positive semidefinite operators, with no restriction on the
trace. In the block convention of Eq.~\eqref{eq:Y-main},
\begin{equation}
Y(C,B)^{\Gamma_1}=\begin{pmatrix}\id_d&C^\dagger\\C&B\end{pmatrix}.
\label{eq:Y-pt}
\end{equation}
Normalization fixes the upper left block of the moment matrix
to \(\id_d\). It does not require the full matrix to have trace one.

For every product positive operator \(A\otimes Q\), its partial
transpose on the first subsystem is \(A^{\mathsf T}\otimes Q\succeq0\).
Since positivity is preserved under finite sums, this gives the cone
inclusion \(\SEP(2,d)\subseteq\PPT(2,d)\) used below.

Fix the local model data \(\rho,D_1,D_2\), a weight \(W\succ0\),
and a real invertible \(G\) satisfying Eq.~\eqref{eq:W-G}.
Fix also a closed convex cone \(\mathcal K\) of Hermitian operators on
\(\mathbb C^2\otimes\mathcal H\). The variables in the cone programs
are \(C\in\mathcal L(\mathcal H)\) and Hermitian \(B\) on \(\mathcal H\).
Let \(\mathcal A_W(C)\) denote
\(\Tr(\rho C)=0\), \(\Tr(E_wC)=1\), and \(\Tr(E_{\bar w}C)=0\),
where \(E_w,E_{\bar w}\) are fixed by the chosen \(G\) through
Eqs.~\eqref{eq:whitening} and \eqref{eq:Wirtinger-E}. Define
\begin{equation}
\mathcal V_W(\mathcal K):=\inf_{C,B}\left\{\Tr(\rho B):
Y(C,B)\in\mathcal K,\;\mathcal A_W(C)\right\}.
\label{eq:VW-def}
\end{equation}
The notation suppresses the fixed choice of \(G\). For \(W=I_2\)
one may take \(G=I_2\), which gives \(E_j=D_j\) and
\(E_w=(D_1-iD_2)/2\) in the same program.

We now consider two choices of the cone \(\mathcal K\) in
Eq.~\eqref{eq:VW-def}. For every \(G\) satisfying Eq.~\eqref{eq:W-G},
the separable cone gives the optimal weighted risk defined in
Eq.~\eqref{eq:tight-general-definition}, while the PPT cone gives
the Nagaoka bound defined in Section~\ref{sec:weight}.

The next theorem establishes both identities. It also shows that
if \(\mathcal K\) contains the separable cone and is contained in the
PPT cone, then \(\mathcal V_W(\mathcal K)\) lies between the Nagaoka
bound and the optimal weighted risk.

\begin{theorem}[Exact cone formulations]
\label{thm:complex-programs}
For any two-parameter local model with tangents linearly independent
over $\mathbb R$ and any
\(W\succ0\), every choice of \(G\) satisfying Eq.~\eqref{eq:W-G}
gives
\begin{equation}
C_{\mathrm{opt}}(W)=\mathcal V_W(\SEP(2,d)),\qquad
C_{\mathrm N}(W)=\mathcal V_W(\PPT(2,d)).
\label{eq:complex-main-general-W}
\end{equation}
In particular, if \(\SEP(2,d)\subseteq\mathcal K\subseteq\PPT(2,d)\),
then
\begin{equation}
C_{\mathrm N}(W)\le\mathcal V_W(\mathcal K)\le C_{\mathrm{opt}}(W).
\label{eq:cone-sandwich}
\end{equation}
\end{theorem}
\begin{proof}
\emph{Separable cone.} By Eq.~\eqref{eq:general-finite-equality}, it
suffices to compute the infimum over strategies with finitely many outcomes.
Whitening preserves the risk and local unbiasedness, and Appendix~\ref{app:real-complex}
identifies the real trace constraints with \(\mathcal A_W(C)\).

For any locally unbiased strategy with finitely many outcomes, write \(M_x\) for
the POVM effects and \(\eta(x)\) for the whitened complex estimator.
Its normalized moment matrix takes the form
\begin{equation}
Y(C,B)=\sum_x
\begin{pmatrix}1\\\overline{\eta(x)}\end{pmatrix}
\begin{pmatrix}1&\eta(x)\end{pmatrix}\otimes M_x.
\label{eq:physical-SEP}
\end{equation}
This matrix is separable, satisfies \(\mathcal A_W(C)\), and has cost
\(\Tr(\rho B)\) equal to the original weighted risk. Hence
\[
\mathcal V_W(\SEP(2,d))\le C_{\mathrm{opt}}^{\mathrm{fin}}(W).
\]
Conversely, suppose \((C,B)\) satisfies the SEP program constraints.
Lemma~\ref{lem:sep-reconstruction} in Appendix~\ref{app:tight-sep}
constructs a POVM with finitely many outcomes and a complex estimator with first
moment \(C\) and second moment no larger than \(B\). The affine equivalence
and inverse whitening give a locally unbiased strategy in the original
coordinates, whose risk is no larger than \(\Tr(\rho B)\). Therefore
\[
C_{\mathrm{opt}}^{\mathrm{fin}}(W)\le\mathcal V_W(\SEP(2,d)).
\]
Together with finite-outcome approximation, these inequalities establish
the SEP identity at any rank. Section~\ref{subsec:finite-outcome-attainment}
uses full rank to realize the second moment of an optimal separable
matrix exactly.

\emph{PPT cone.} By Appendix~\ref{app:real-complex}, the complex
first moments \(C\) satisfying \(\mathcal A_W(C)\) correspond
bijectively to Hermitian pairs \(X'_1,X'_2\) satisfying
\(\Tr(\rho X'_k)=0\) and \(\Tr(E_jX'_k)=\delta_{jk}\).
Equation~\eqref{eq:whitening} maps the original pairs onto this
set bijectively. Appendix~\ref{app:whitening} transforms the objective
for the chosen weight \(W\), giving
\begin{equation}
\Cn(W)=\inf_{X'_1,X'_2}\left\{\Tr\!\left[\rho((X'_1)^2+(X'_2)^2)\right]
+\left\|\sqrt\rho\,i[X'_1,X'_2]\sqrt\rho\right\|_1\right\},
\label{eq:nagaoka-trace}
\end{equation}
with the transformed affine conditions just stated. In particular,
for \(W=I_2\) we may take \(G=I_2\). Define
\begin{equation}
C=X'_1+iX'_2,\qquad S=(X'_1)^2+(X'_2)^2,\qquad K=i[X'_1,X'_2].
\label{eq:CSK}
\end{equation}
Then
\begin{equation}
C^\dagger C=S+K,\qquad CC^\dagger=S-K.
\label{eq:C-products}
\end{equation}
By the Schur complement of \(Y(C,B)\) and its partial transpose,
\begin{equation}
Y(C,B)\in\PPT(2,d)
\quad\Longleftrightarrow\quad
B\succeq C^\dagger C,\quad B\succeq CC^\dagger.
\label{eq:PPT-schur}
\end{equation}
Writing \(T=B-S\), this is equivalent to \(T\succeq\pm K\). Taking the infimum over \(T\) gives the trace norm expression
\begin{equation}
\inf_{T\succeq K,\;T\succeq-K}\Tr(\rho T)
=\left\|\sqrt\rho K\sqrt\rho\right\|_1.
\label{eq:trace-var}
\end{equation}
Consequently, taking the infimum over \(B\) in the PPT program, for each fixed whitened pair \(X'_1,X'_2\), gives exactly the Nagaoka objective in Eq.~\eqref{eq:nagaoka-trace}. This infimum identity is proved in Appendix~\ref{app:nh-ppt}, including the case in which \(\rho\) is rank deficient.
Taking the infimum over all \(C\) satisfying \(\mathcal A_W(C)\)
therefore yields \(\mathcal V_W(\PPT(2,d))=\Cn(W)\).

Finally, the inclusion of the sets of allowed moment matrices under
\(\SEP(2,d)\subseteq\mathcal K\subseteq\PPT(2,d)\) gives the sandwich
inequalities, since the objective and affine conditions are the same.
\end{proof}

Equality of the cones guarantees tightness for every model with
independent tangents in dimension $d$. For a given model, the two
infima can agree even when the cones differ.

\section{Tightness of the Nagaoka Bound and Attainment of the Optimal Risk}
\label{sec:block}
\label{sec:attainment}

Throughout this section the two tangent operators are linearly
independent over $\mathbb R$. By Theorem~\ref{thm:complex-programs},
tightness is equivalent to equality of the SEP and PPT infima.
We first give a sufficient condition in terms of common blocks of the
local data. We then ask when a finite-outcome strategy attains the
optimal risk.

\subsection{Tightness under a common block decomposition}

The Peres--Horodecki criterion states that positivity under partial
transpose is equivalent to separability for bipartite systems of
dimensions \(2\otimes2\) and \(2\otimes3\)
\cite{Peres1996,Horodecki1996}. In terms of the cones defined in
Section~\ref{sec:complex-cones}, this gives
\begin{equation}
\PPT(2,d)=\SEP(2,d),\qquad d\le3.
\label{eq:PPT=SEP-lowdim}
\end{equation}

We can apply the Peres--Horodecki criterion separately to the common
blocks of $\rho,D_1,D_2$. Indeed, for a fixed weight and choice of
whitening, the objective and affine constraints involve only trace
pairings with these three operators. Pinching the quantum subsystem
along the common blocks therefore maps any moment matrix satisfying
the PPT program constraints
to a block-diagonal matrix while preserving the objective and the
global affine constraints. If each quantum block has dimension at
most three, the corresponding block of the pinched matrix is
separable by the Peres--Horodecki criterion. Combining these
blockwise separable decompositions gives a globally separable moment
matrix of the same cost.

\begin{theorem}[Tightness under a common block decomposition]
\label{thm:block}
Consider a two-parameter model on a finite-dimensional Hilbert
space $\mathcal H$ with tangent operators $D_1,D_2$ linearly
independent over $\mathbb R$. Suppose there exists
a finite family of mutually orthogonal projections \(\{P_s\}_s\)
satisfying
\[
\sum_s P_s=\id_d,
\]
such that, at the estimation point,
\begin{equation}
[P_s,\rho]=[P_s,D_1]=[P_s,D_2]=0
\qquad\text{for every }s,
\label{eq:block-commute}
\end{equation}
and
\begin{equation}
\operatorname{rank}P_s\le3
\qquad\text{for every }s.
\label{eq:block-dim}
\end{equation}
Then, for every real symmetric positive definite weight matrix \(W\),
\begin{equation}
\Ct(W)=\Cn(W).
\label{eq:block-theorem}
\end{equation}
\end{theorem}

The proof is given in Appendix~\ref{app:block-proof}. The
conditions for local unbiasedness remain global after pinching. The
contributions from all blocks enter the same affine constraints. Thus,
the theorem does not require each block to satisfy local unbiasedness
separately. In particular, the tangent operators need not commute
with each other, and the reference state need not be full rank.

The block reduction also preserves the statistical problem at the level
of measurements: compressing or embedding a POVM gives the same reference
and tangent measures with the same estimator.
Appendix~\ref{app:block-local-data} establishes these two directions and
the coupled sector form of the optimization. Only the first-order local
data are recovered, not necessarily the state family in a neighborhood.

There are two immediate ways to meet the block condition: a qutrit
already fits in a single block, while two identical qubit copies split
into a three-dimensional symmetric and a one-dimensional antisymmetric
subspace.

\begin{corollary}[Qutrit models]
\label{cor:qutrit}
Every two-parameter qutrit model with linearly independent tangent operators satisfies
\begin{equation}
\Ct(W)=\Cn(W)
\qquad\text{for every }W\succ0.
\label{eq:qutrit-cor}
\end{equation}
\end{corollary}
\begin{proof}
Apply Theorem~\ref{thm:block} with the single projection \(P_1=I_3\).
\end{proof}

The threshold at dimension three is sharp even for full-rank models.
Appendix~\ref{app:dimension-four-gap} proves a uniform gap of infima
for the four-dimensional example of Conlon et al.~\cite{ConlonExtended2025}.
Appendix~\ref{app:full-rank-gap} uses this gap to construct, for every
$d\ge4$, a two-parameter model with independent tangents, a full-rank reference state
and $\Ct(I_2)>\Cn(I_2)$. The next corollary illustrates how a common
block decomposition can give equality in a higher total dimension.

For identical copies of full-rank states, Schur--Weyl reduction is a general means of
preserving the two optimization values \cite{ZhangHayashiSW2026}.
For two identical copies of a qubit, the triplet and singlet sectors
have dimensions three and one. Theorem~\ref{thm:block} thus gives
tightness for any rank of the reference state.

\begin{corollary}[Two-copy qubit models]
\label{cor:two-copy}
Let \(\rho_\theta\) be a differentiable two-parameter qubit model
whose single-copy tangent operators are linearly independent over $\mathbb R$. For joint
estimation on two copies and every \(W\succ0\),
\begin{equation}
\Ct^{(2)}(W)=\Cn^{(2)}(W).
\label{eq:two-copy-cor}
\end{equation}
\end{corollary}

\begin{proof}
The two-copy Hilbert space has the triplet--singlet
decomposition
\begin{equation}
(\mathbb C^2)^{\otimes2}
=\mathcal H_+\oplus\mathcal H_-,
\qquad
\dim\mathcal H_+=3,\quad\dim\mathcal H_-=1,
\label{eq:3plus1}
\end{equation}
where \(\mathcal H_+\) and \(\mathcal H_-\) are the symmetric and
antisymmetric subspaces, respectively. The two-copy reference state
and tangent operators are
\begin{equation}
R=\rho\otimes\rho,
\qquad
T_a=D_a\otimes\rho+\rho\otimes D_a.
\label{eq:two-copy-data}
\end{equation}
Taking the partial trace over the second factor gives
\(\operatorname{Tr}_2 T_a=D_a\), since \(\Tr\rho=1\) and
\(\Tr D_a=0\). Hence real linear independence of \(D_1,D_2\)
implies real linear independence of \(T_1,T_2\). By
Proposition~\ref{prop:feasibility}, a locally unbiased strategy thus exists for two copies.
The operators \(R,T_1,T_2\) commute with the swap operator, which acts
as \(+1\) on the symmetric subspace and \(-1\) on the antisymmetric
subspace. The triplet--singlet decomposition therefore allows us
to apply Theorem~\ref{thm:block} to the two-copy local data.
\end{proof}

Even a tight Nagaoka bound can exceed the Holevo bound.
For full-rank two-parameter models, Conlon et al.~\cite{ConlonGapV4}
proved that a strict gap between these bounds at one copy persists
at every finite copy number.

\subsection{Attainment with finitely many outcomes at full rank}
\label{subsec:finite-outcome-attainment}

Neither approximation by finite measurements nor tightness of the
Nagaoka bound guarantees an optimizer. At full rank an optimal strategy
with finitely many outcomes exists in any dimension, independently of
the block condition.

\begin{theorem}[Attainment with finitely many outcomes at full rank]
\label{thm:attainment}
Consider a finite-dimensional two-parameter model with $\rho\succ0$
and tangents linearly independent over $\mathbb R$. For every $W\succ0$ there exists
a POVM with finitely many outcomes and a locally unbiased estimator attaining the
optimal weighted risk, so that
\begin{equation}
R_W(M^\star,\hat\theta^\star)=\Ct(W).
\label{eq:attainment-main}
\end{equation}
No assumption on the block structure is required.
\end{theorem}

The paper \cite{HayashiOuyang2023} established finite-outcome reductions under a
full-rank assumption and gave an explicit bound on the number of
outcomes. For a full-rank reference state,
Yamagata obtains attainment by combining a bound on the support size
with compactness and continuity of the classical Fisher information
\cite[App.~C of the arXiv version]{YamagataSupport2026}. Appendix~\ref{app:attainment}
gives a direct attainment proof in the cone formulation and reconstructs
the measurement and estimator from an optimal separable moment matrix.
Full rank plays two roles. It makes the cost sublevel sets in the
SEP program compact, so an optimal moment matrix exists. At an optimum
it also excludes nonzero terms with vanishing first auxiliary component
in the reconstruction lemma. The reconstructed strategy therefore
realizes the optimal second moment exactly.

\begin{corollary}[Attainment of the Nagaoka bound at full rank]
\label{cor:nagaoka-attainability}
Under the hypotheses of Theorem~\ref{thm:block} with $\rho\succ0$,
a locally unbiased strategy with finitely many outcomes attains $\Cn(W)$
for every $W\succ0$. This includes two identical copies of a full-rank
qubit with independent tangents.
For a single full-rank qutrit with two independent tangents, an optimal
POVM can be chosen with at most five rank-one effects.
\end{corollary}
\begin{proof}
Theorem~\ref{thm:block} establishes equality of the optimal weighted risk and
the Nagaoka bound, while Theorem~\ref{thm:attainment} guarantees a
finite-outcome strategy attaining the optimal weighted risk. The same strategy
therefore attains the Nagaoka bound.

For a single qutrit, let $Y=Y(C,B)$ be an optimal separable moment
matrix as in Appendix~\ref{app:attainment}. For a separable $2\otimes3$
state, the minimum number of pure product terms equals the larger
of the ranks of the state and its partial transpose~\cite{ChenDjokovic2012}.
Applying this result to $Y/\Tr Y$ and rescaling, we need only show
that both $Y$ and $Y^{\Gamma_1}$ have rank at most five.

By \eqref{eq:PPT=SEP-lowdim} and \eqref{eq:PPT-schur}, the two Schur complements
$B-C^\dagger C$ and $B-CC^\dagger$ are positive semidefinite.
They have the same trace. If either were positive definite, the other
would have a unit eigenvector $v$ of positive eigenvalue. Replacing
$B$ by $B-\epsilon vv^\dagger$ for sufficiently small $\epsilon>0$
would preserve both inequalities and all affine constraints, while
decreasing the cost by $\epsilon v^\dagger\rho v>0$. Thus both
complements are singular and
\[
 \operatorname{rank}Y=3+\operatorname{rank}(B-C^\dagger C)\le5,\qquad
 \operatorname{rank}Y^{\Gamma_1}=3+\operatorname{rank}(B-CC^\dagger)\le5.
\]
Thus $Y$ is a sum of at most five rank-one product terms.
Lemma~\ref{lem:sep-reconstruction} yields at most one rank-one effect
per term, and Appendix~\ref{app:attainment} ensures exact attainment.
\end{proof}

Five outcomes are necessary even with unrestricted effect ranks for
the example in Appendix~\ref{app:attainment} with $\rho=I_3/3$, $W=I_2$ and
\[
 D_1=\frac1{57}\begin{pmatrix}0&16&0\\16&0&6\\0&6&0\end{pmatrix},
 \qquad
 D_2=\frac{i}{17}\begin{pmatrix}0&-16&0\\16&0&-2\\0&2&0\end{pmatrix}.
\]

At a singular reference state the compactness argument can fail.
For example, Appendix C of the arXiv version of
Ref.~\cite{YamagataSupport2026} gives a smooth two-parameter
qutrit model of rank two. For every positive definite weight, no strategy
with finitely many outcomes attains the infimum. By Corollary~\ref{cor:qutrit} and
Eq.~\eqref{eq:general-finite-equality}, its Nagaoka value nevertheless
equals the infima for both outcome classes.

\subsection{Formal verification in Lean}
\label{subsec:lean-verification}

In Lean 4.24.0, we formalized Theorem~\ref{thm:block} under the name
\texttt{CETheorem.}\allowbreak\texttt{theorem\_4\_1}. The formalization
covers general measurable outcome spaces, arbitrary positive definite
weights and reference states of any rank. Its statement uses the common
orthogonal projections, and the proof constructs the corresponding isometries.
The versioned release~\cite{ZhangLean2026} includes the source, pinned
dependencies, build instructions, an independent import test, a signature
check and an axiom audit. The only axioms reported were \texttt{propext},
\texttt{Classical.choice} and \texttt{Quot.sound}.

\section{Two-Copy Precision of Real Qubits}
\label{sec:applications}

For two identical copies of a qubit with independent tangents,
Corollary~\ref{cor:two-copy} gives $\Ct^{(2)}(W)=\Cn^{(2)}(W)$ for
every $W\succ0$. At full rank Corollary~\ref{cor:nagaoka-attainability}
also guarantees an optimal strategy with finitely many outcomes. We now evaluate
this risk, construct an optimal measurement and study how many outcomes
it requires. For these explicit results we assume that the reference
state and both tangents are real in a common basis.

\Needspace{10\baselineskip}
\subsection{Reduction to the canonical local qubit model}
\label{subsec:real-qubit-canonical}

Let $\{\rho_\theta\}$ be an arbitrary qubit model differentiable
at $\theta=0$ on an open parameter domain in $\mathbb R^2$.
We assume that $\rho_0$ and the tangent operators
$D_a=\partial_{\theta_a}\rho_\theta|_{\theta=0}$, $a=1,2$,
are real in a common basis and that $D_1,D_2$ are linearly independent
over $\mathbb R$. The common basis need only work for these three
operators at the reference point. Complex conjugation in this basis
fixes all three operators and thus defines a local antiunitary symmetry
in the sense of Miyazaki and Matsumoto~\cite{MiyazakiMatsumoto2022}.

In the common real basis, write
\[
 \rho_\theta=\tfrac12\bigl(I+\boldsymbol s(\theta)\cdot\boldsymbol\sigma\bigr),
 \qquad
 \boldsymbol s_0=\boldsymbol s(0),\quad
 \boldsymbol v_a=\left.\partial_{\theta_a}\boldsymbol s(\theta)\right|_{\theta=0},
\]
where $\boldsymbol\sigma=(\sigma_x,\sigma_y,\sigma_z)$.
Reality of $\rho_0,D_1,D_2$ puts $\boldsymbol s_0,\boldsymbol v_1,\boldsymbol v_2$
in the $xz$ plane. Equivalently, the three Bloch vectors lie in a common
plane through the origin, since a unitary can rotate any such plane to
the $xz$ plane. Linear independence of $D_1,D_2$ is equivalent to
linear independence of $\boldsymbol v_1,\boldsymbol v_2$. Let
$r=\|\boldsymbol s_0\|_2$. If $r=1$, then the differentiable function
$\|\boldsymbol s(\theta)\|_2^2$ attains its maximum at $\theta=0$, so
$\boldsymbol s_0\cdot\boldsymbol v_a=0$ for both $a$. The two tangent
vectors would then lie on the same line in the real Bloch plane.
Hence the common real basis and independent tangents imply $0\le r<1$.

First rotate the real Bloch plane about the $y$ axis, using a
unitary $U$ for which the rotated reference vector has coordinates
$(0,r)$ in the order $(x,z)$. For $r=0$ any choice of axes in the plane
will do. Let $J$ be the $2\times2$ matrix whose columns are the
$(x,z)$ components of the rotated tangent vectors. Their independence
makes $J$ invertible, with no orthogonality requirement. Set $\eta=J\theta$ and
write the transformed model as
$\widetilde\rho_\eta=U\rho_{J^{-1}\eta}U^\dagger$. Its reference
Bloch vector is $(0,r)$ in the rotated plane, and the $(x,z)$
components of its Bloch derivatives are the columns of
$JJ^{-1}=I_2$. Their $y$ components remain zero. Thus
\[
 \widetilde\rho_0=\tfrac12(I+r\sigma_z),\qquad
 \left.\partial_{\eta_1}\widetilde\rho_\eta\right|_{\eta=0}
   =\tfrac12\sigma_x,\qquad
 \left.\partial_{\eta_2}\widetilde\rho_\eta\right|_{\eta=0}
   =\tfrac12\sigma_z.
\]
The affine model with these data is
\begin{equation}
 \rho^{\mathrm{can}}_\eta
 =\tfrac12\bigl(I+\eta_1\sigma_x+(r+\eta_2)\sigma_z\bigr),
 \qquad \eta_1^2+(r+\eta_2)^2<1,\quad 0\le r<1.
 \label{eq:real-qubit-model}
\end{equation}
At $\eta=0$, the models $\widetilde\rho_\eta$ and
$\rho^{\mathrm{can}}_\eta$ have the same density matrix and
the same two first partial derivatives.
Equivalently,
$\widetilde\rho_\eta-\rho^{\mathrm{can}}_\eta=o(\|\eta\|)$ as
$\eta\to0$. By Eq.~\eqref{eq:two-copy-data}, their tensor squares
also have the same reference state and first derivatives. These
data determine the outcome probabilities and their first
derivatives at the reference point, so the canonical model
represents the same two-copy local estimation problem in the
$\eta$ coordinates.

To compare with the original coordinates, conjugate a two-copy
POVM by $U^{\otimes2}$ and set $\hat\eta=J\hat\theta$. The original
model at $\theta$ and the unitarily transformed model $\widetilde\rho$
at $\eta=J\theta$ give identical probabilities for the original and
conjugated measurements, respectively. If
$\hat\theta$ is locally unbiased, then $\hat\eta$ has zero mean at
the reference point and its response in $\eta$ coordinates is
$JI_2J^{-1}=I_2$. With $V_\eta=JV_\theta J^{\mathsf T}$, the risks
satisfy
\[
 \Tr(W_{\rm old}V_\theta)=\Tr(WV_\eta),
 \qquad W=J^{-\mathsf T}W_{\rm old}J^{-1}.
\]
The inverse transformations take a locally unbiased strategy for
the canonical model back to the original model with the same risk.

At $r>0$, $\eta_1$ is transverse to the reference Bloch vector
and $\eta_2$ is radial. In the order $(\eta_1,\eta_2)$, write the transformed
weight as
\begin{equation}
 W=\begin{pmatrix}w_\perp&c\\c&w_\parallel\end{pmatrix}\succ0.
 \label{eq:real-qubit-weight}
\end{equation}
At $r=0$, rotations in the real Bloch plane leave the reference state
fixed, so the axes can be chosen to diagonalize any such weight.

In experiments on joint estimation of phase and phase diffusion with
two copies of an equatorial qubit \cite{Roccia2018,WangBell2026}, the
phase rotates the Bloch vector within the plane and diffusion changes
its length.

Equation~\eqref{eq:real-qubit-model} is Yamagata's real qubit family
at $(x,z)=(0,r)$, with $(x,z)=(\eta_1,r+\eta_2)$.
For two copies, the triplet and singlet blocks give the nine-outcome
bound in Ref.~\cite[Sec.~4]{YamagataSupport2026}. We now evaluate
the optimal risk in these coordinates.

\subsection{Exact value for arbitrary positive definite weights}
\label{subsec:real-qubit-precision}

By the symmetry reduction in Appendix~\ref{subsec:real-qubit-reduction},
we may use real first moments with separate triplet and singlet blocks.
The weighted commutator is then real skew-symmetric with three
independent entries on the triplet. Its trace norm is twice the
Euclidean length of this triple. Writing the length as a maximum
of scalar products over the unit ball gives a quadratic problem for
each fixed direction $n$. Let $g_r(n)$ denote its minimum in units
of $w_\perp$. By Lemma~\ref{lem:ball},
\[
 \Cn^{(2)}(W)=w_\perp\max_{\|n\|_2\le1}g_r(n)
 \ \ge\ w_\perp g_r(n_+)=B_r(W),\qquad n_+=(0,0,1).
\]
At the positive pole $n_+$ the quadratic minimum can be computed
explicitly and leaves one complex parameter free. We use that freedom
to test whether restoring the full commutator norm preserves the
minimum. With $s_r=\sqrt{1-r^2}$, the pole gives
\begin{equation}
 B_r(W)=w_\perp\left(\frac12-\frac{r^2}{4(1+r^2)}\right)
       +\frac{1-r^2}{2}w_\parallel+\frac{s_r}{2}\sqrt{\det W}.
 \label{eq:real-qubit-closed}
\end{equation}
To determine when $\Cn^{(2)}(W)=B_r(W)$, separate the two weight ratios
\[
 \chi=\frac{c}{w_\perp},\qquad \delta=\frac{\sqrt{\det W}}{w_\perp}
\]
from the three coefficients that depend only on the radius,
\[
 \ell_r=\frac{1}{s_r(1+r^2)},\qquad
 t_r=\frac{r^2(3+r^2)}{(1-r^4)s_r},\qquad
 b_r=\frac{8r^4}{s_r^3(1+r^2)^2}.
\]
Then $B_r(W)$ equals the Nagaoka bound precisely when
\begin{equation}
 (t_r-\delta)\big((\ell_r-\delta)^2+\chi^2\big)\le b_r\chi^2.
 \label{eq:closed-condition}
\end{equation}

For the remaining calculations, put $p=(1+r)/2$, $q=(1-r)/2$ and
$m=pq$. If Eq.~\eqref{eq:closed-condition} fails, at least one maximizing direction lies in
the open ball. There the quadratic minimum in units of $w_\perp$ is
$N(n)/(2m^2D(n))$, with $D(n)>0$. Equation~\eqref{eq:det-polynomials}
defines both polynomials. To find the maximum value $t$ in
these units, set $P(n,t)=N(n)-2m^2tD(n)$. The stationarity condition
below differentiates only in $n$.

\Needspace{11\baselineskip}
\begin{theorem}[Two-copy Nagaoka bound for real qubits]
\label{thm:weighted-nagaoka}
Consider two copies of the model \eqref{eq:real-qubit-model} at the
reference point, with any $W\succ0$ as in Eq.~\eqref{eq:real-qubit-weight}.
If \eqref{eq:closed-condition} holds, $\Cn^{(2)}(W)=B_r(W)$.
Otherwise $\Cn^{(2)}(W)>B_r(W)$ and $\Cn^{(2)}(W)=w_\perp t$, where
$t$ is the unique real value for which there exists $n\in\mathbb R^3$
with
\begin{equation}
 \|n\|_2<1,\qquad P(n,t)=0,\qquad \nabla_nP(n,t)=0.
 \label{eq:weighted-polynomial-system}
\end{equation}
When \eqref{eq:closed-condition} fails, a commuting pair of first moments
minimizes the Nagaoka objective.
\end{theorem}

\noindent\textit{Proof outline.}
The proof in Appendix~\ref{subsec:proof-weighted-nagaoka} first asks
whether some minimizer at $n_+$ retains its cost when the full
commutator norm is restored. This gives \eqref{eq:closed-condition}.
If the test fails, neither pole maximizes the dual
\eqref{eq:real-qubit-dual-max}. Any other boundary maximizer and
its reflection have an interior midpoint that also maximizes the
dual by concavity. At an interior maximum, stationarity gives both
\eqref{eq:weighted-polynomial-system} and a vanishing commutator.
Concavity fixes the value $t$ for all such solutions.

At $r=0$, Eq.~\eqref{eq:closed-condition} holds for every positive
definite weight, giving $\big(\Tr W+\sqrt{\det W}\big)/2$.

\subsection{One-variable evaluation for diagonal weights}
\label{subsec:real-qubit-diagonal}

For $W=\operatorname{diag}(w_\perp,w_\parallel)$ we have $\chi=0$
and $\delta=\sqrt{w_\parallel/w_\perp}$. The test becomes
$(t_r-\delta)(\ell_r-\delta)^2\le0$. Thus either $\delta\ge t_r$
or $\delta=\ell_r$ suffices, and these alternatives exhaust the test.

Since $t_r$ increases from zero to infinity, the first alternative
holds precisely up to the unique critical radius $r_*(W)\in(0,1)$
defined by
\begin{equation}
 t_{r_*(W)}=\delta=\sqrt{w_\parallel/w_\perp}.
 \label{eq:real-qubit-threshold}
\end{equation}
Above this radius the closed formula still applies if $\delta=\ell_r$.
The following one-variable calculation covers the entire range
$r>r_*(W)$, including that exception.

By Lemma~\ref{lem:real-qubit-commuting}, we may restrict the
minimization to commuting pairs of the form
\eqref{eq:real-qubit-operators}. In the ordered triplet basis
$(|00\rangle,|\Psi^+\rangle,|11\rangle)$, with
$|\Psi^+\rangle=(|01\rangle+|10\rangle)/\sqrt2$, let
$a=\langle 00|X_1|\Psi^+\rangle$ and $b=\langle\Psi^+|X_1|11\rangle$
be the adjacent entries of the transverse first moment $X_1$.
Appendix~\ref{subsec:real-qubit-commuting-evaluation} shows that
one can minimize over $a,b>0$, so the scalar parameter is $k=b/a>0$.
Fixing $k$ fixes the scale of $X_1$ through its response equation
and determines its triplet eigenbasis. Together with the singlet,
this gives a projective measurement. Optimizing the radial estimates
for that measurement is a classical one-parameter problem. The positive
and negative eigenvalues of $X_1$ share the same radial estimate by
symmetry. We group those outcomes only in the radial calculation,
keeping their signs for transverse estimation. The resulting three
groups give the three terms of the radial Fisher information $G_r(k)$.
The minimum radial variance is $1/G_r(k)$, leaving only $k$ to optimize.
Explicitly, the information and weighted risk are
\begin{align*}
 G_r(k)&=\frac{(pk^2-q)^2}{(1+k^2)(q^2+p^2k^2)}
 +\frac{(1-k^2)^2}{4(1+k^2)(p+qk^2)}+\frac{r^2}{4pq},\\
 f_{r,W}(k)&=w_\perp\frac{p+qk^2}{2(p+qk)^2}
             +\frac{w_\parallel}{G_r(k)}, \qquad k>0.
\end{align*}
The first term of $f_{r,W}$ is the transverse cost, and the second
is the radial cost. Set
$D_r(k)=4m(p+qk^2)(q^2+p^2k^2)$ and $A_r(k)=D_r(k)G_r(k)$.
Appendix~\ref{subsec:real-qubit-commuting-evaluation} gives the
quartic expansion of $A_r$ and shows that clearing the denominators
in $f_{r,W}'(k)=0$ gives $P_{r,W}(k)=0$, where
\[
 P_{r,W}(k)=w_\perp m(k-1)A_r(k)^2+
 w_\parallel(p+qk)^3
 \bigl(D_r'(k)A_r(k)-D_r(k)A_r'(k)\bigr),
\]
with primes denoting derivatives with respect to $k$.

\Needspace{11\baselineskip}
\begin{theorem}[One-variable formula for diagonal weights]
\label{thm:real-qubit-diagonal}
For two copies of the model \eqref{eq:real-qubit-model} and diagonal
$W$, the Nagaoka bound is $B_r(W)$ for $0\le r\le r_*(W)$.
For $r_*(W)<r<1$ it is
\begin{equation}
 \Cn^{(2)}(W)
 =\min_{\substack{k>0\\P_{r,W}(k)=0}} f_{r,W}(k).
 \label{eq:real-qubit-algebraic}
\end{equation}
For $r>r_*(W)$, the polynomial $P_{r,W}$ is nonzero of degree at most
nine, its positive roots form a finite nonempty set, and
there exists a commuting pair of first moments minimizing the Nagaoka
objective.
\end{theorem}

\noindent\textit{Proof outline.}
For $r\le r_*(W)$, Theorem~\ref{thm:weighted-nagaoka} gives $B_r(W)$.
For $r>r_*(W)$, Appendix~\ref{subsec:proof-diagonal-nagaoka} shows that
a global minimum is attained by a commuting pair of the form
\eqref{eq:real-qubit-operators}. Within that class, minimizing first
over $X_2$ at fixed $X_1$ leaves only the ratio $k=b/a$ to optimize.
The formula in \eqref{eq:real-qubit-algebraic} applies
throughout $r>r_*(W)$, including the exception $\delta=\ell_r$.
At that exceptional weight ratio the minimum is also $B_r(W)$, and both commuting and
noncommuting pairs attain it.

At identity weight, $r_*(I_2)=\sqrt{x_0}\simeq0.4998656104$, where
$x_0$ is the unique positive root of
$x^5+4x^3+11x^2+x-1=0$. Here $B_r(I_2)=
1-r^2/2+\sqrt{1-r^2}/2-r^2/[4(1+r^2)]$. Above $r_*(I_2)$ the
exception $\ell_r=1$ occurs at $r^2=(\sqrt5-1)/2$.
At $r=1/2$ and $W=I_2$, the three positive roots and their risks
are approximately
\[
 \begin{array}{c|ccc}
 k &0.03365195 &0.67953014 &2.99855744\\
 f_{r,W}(k)&1.25918663&2.94873976&1.25801270 .
 \end{array}
\]
Among the three positive roots, $k\simeq2.99855744$ gives the lowest risk.

For comparison with the SLD bound, the two-copy SLD information
matrix is $\operatorname{diag}(2,2/(1-r^2))$ by additivity.
Where Eq.~\eqref{eq:real-qubit-closed} gives the optimum, the excess
above the weighted SLD bound is therefore
$\sqrt{w_\perp w_\parallel}\sqrt{1-r^2}/2
 -w_\perp r^2/[4(1+r^2)]$.

\subsection{Construction of an optimal measurement}
\label{subsec:real-qubit-measurement}

The calculations above give minimizing first moments $X_1,X_2$ for the
Nagaoka objective. We now use this pair to construct the measurement
and the two estimates. We count nonzero POVM effects on the original
two-copy space. The minimum is taken over all optimal locally unbiased
strategies, allowing effects of arbitrary rank.

\begin{theorem}[Outcome counts for optimal two-copy measurements]
\label{thm:real-qubit-optimal-measurement}
For the model \eqref{eq:real-qubit-model} with $0\le r<1$ and any
$W\succ0$, the minimum number of outcomes is five if
Eq.~\eqref{eq:closed-condition} holds strictly and four if its two sides
are equal. If Eq.~\eqref{eq:closed-condition} holds with equality or
fails, a projective measurement with at most four outcomes attains the optimum.
\end{theorem}

\begin{center}
\small
\setlength{\tabcolsep}{5pt}
\begin{tabular}{@{}llcl@{}}
\toprule
Eq.~\eqref{eq:closed-condition} & Optimal risk & Minimum outcomes & Optimal measurement\\
\midrule
Strict & $B_r(W)$ & $5$ & Triplet dilation and singlet\\
Equality & $B_r(W)$ & $4$ & Joint eigenbasis\\
Fails & $>B_r(W)$ & $\le 4$ & Joint eigenbasis\\
\bottomrule
\end{tabular}
\end{center}

At $W=I_2$ and $r=0$, the risk is $3/2$ and four outcomes are
necessary and sufficient, in agreement with Zhang and
Suzuki~\cite[Sec.~4.1.3]{ZhangSuzuki2024}. Their numerical study
\cite[Sec.~5.1]{ZhangSuzuki2024} reported four outcomes for two copies
across the radii tested. For $0<r<r_*(I_2)$, however, $t_r<1$ and
$\ell_r\ne1$, so Eq.~\eqref{eq:closed-condition} holds strictly.
Theorem~\ref{thm:real-qubit-optimal-measurement} therefore requires
five outcomes for exact optimality in this interval.

When Eq.~\eqref{eq:closed-condition} holds, the positive pole maximizes
the dual objective. Appendix~\ref{subsec:real-qubit-measurement-proof}
uses this fact to show that the singlet requires a separate outcome
and that each other outcome covers at most one triplet direction
after symmetrization. Three triplet outcomes would force the first
moments to commute, which strict inequality in Eq.~\eqref{eq:closed-condition}
rules out.

For the first two rows, use the pole minimizers in
\eqref{eq:pole-minimizers}. If $(\ell_r-\delta)^2+\chi^2>0$,
the free parameter is fixed by setting the first two commutator
entries in \eqref{eq:real-qubit-pole-commutator} to zero.
At equality in Eq.~\eqref{eq:closed-condition} choose a commuting
minimizer as in Lemma~\ref{lem:real-qubit-boundary-commuting}, including
when $(\ell_r-\delta)^2+\chi^2=0$. For the last row, recover commuting
moments from an interior solution of \eqref{eq:weighted-polynomial-system}
using \eqref{eq:dual-interior} and \eqref{eq:real-qubit-recover-moments}.

For a commuting pair, measure a common eigenbasis on the triplet and
the singlet projection. Each outcome is assigned the two eigenvalues of
$X_1,X_2$ on its subspace. For the pair obtained under strict inequality
in \eqref{eq:closed-condition}, Lemma~\ref{lem:real-triplet-realization}
extends the transformed triplet moments to a commuting pair on a
four-dimensional space. The four joint eigenprojections, compressed
to the original triplet, form a POVM on that block. The estimator uses
their joint eigenvalues after undoing the weight transformation. The
singlet contributes one more outcome. The extension is chosen so that
the cost added by the second moments equals the commutator term of the
Nagaoka objective.

For diagonal weights and $r>r_*(W)$, any positive root minimizing
$f_{r,W}$ in Eq.~\eqref{eq:real-qubit-algebraic} gives the four-outcome
strategy in Appendix~\ref{subsec:real-qubit-diagonal-measurement}.
For the original local model, undo the unitary and parameter changes
of Section~\ref{subsec:real-qubit-canonical}.

\section{Discussion and Conclusion}
\label{sec:discussion}

We have shown that the optimal risk and the Nagaoka bound admit a common
formulation in terms of the complex moment matrix.
Theorem~\ref{thm:complex-programs} applies to two-parameter models with linearly independent tangent
operators and every positive definite weight. Combining the two real
estimates into one complex estimate reduces the auxiliary dimension
from three to two. The two optimization problems have the same objective
and affine constraints, but use the separable and PPT cones, respectively.
Equation~\eqref{eq:cone-sandwich} gives an intermediate bound for each
cone between the separable and PPT cones. For two parameters, Yamagata's maximum block
Cram\'er--Rao bound~\cite{YamagataBlock2026} also lies between the optimal
risk and the Nagaoka bound. Yamagata varies the coupling between tangent
directions rather than the cone of moment matrices.

Using this formulation, we have established that the Nagaoka bound is tight
whenever the reference state and the two tangent operators admit a common
orthogonal block decomposition with each block of dimension at most three
(Theorem~\ref{thm:block}). The criterion applies at any
rank of the reference state and for every positive definite weight. It
imposes no upper bound on the total finite dimension of the Hilbert space.
Section~\ref{subsec:lean-verification} describes the formal verification of
this theorem in Lean~\cite{ZhangLean2026}.
For two identical qubit copies, the triplet and singlet blocks have
dimensions three and one. Tightness therefore holds in dimension four
without requiring real local data in a common basis.
We have given a direct proof of the strict gap between the infima for the
four-dimensional example of Conlon et al.~\cite{ConlonExtended2025}
(Appendix~\ref{app:dimension-four-gap}).
We have also constructed full-rank models exhibiting strict gaps at identity
weight in every dimension at least four (Appendix~\ref{app:full-rank-gap}).
Thus three is the largest dimension with a universal guarantee of tightness
for two parameters. For comparison, Yamagata and Ikeura~\cite[Experiments~3 and~4]{YamagataIkeura2026}
certify strict gaps above the NH bound for three-parameter two-copy qubit
models at selected weights and for full eight-parameter qutrit models.

At a full-rank reference state, we have shown how to construct an optimal
measurement with finitely many outcomes and a locally unbiased estimator
directly from an optimal separable moment matrix (Theorem~\ref{thm:attainment}).
No block condition is needed.
At any rank, Eq.~\eqref{eq:general-finite-equality} ensures that strategies
with finitely many outcomes can approach the infimum arbitrarily closely,
even when no minimum exists.
We have also bounded the number of outcomes needed for estimation on a
single full-rank qutrit with independent tangents
(Corollary~\ref{cor:nagaoka-attainability}). At most
five rank-one POVM effects suffice to attain the optimal risk for every
positive definite weight.
The example in Appendix~\ref{app:attainment} shows that five outcomes can
be necessary even with effects of arbitrary rank.

We have determined the optimal risk explicitly and constructed an optimal
measurement for two identical copies of a qubit when the reference state
and both tangent operators are real in a common basis. For every positive definite
weight $W$, the optimal risk equals $B_r(W)$ if and only if
Eq.~\eqref{eq:closed-condition} holds. Theorem~\ref{thm:real-qubit-optimal-measurement}
shows that the minimum number of outcomes is five when the inequality
holds strictly and four when its two sides are equal, even with effects
of arbitrary rank. If the inequality fails, the optimal risk exceeds
$B_r(W)$ and is determined by Eq.~\eqref{eq:weighted-polynomial-system}. A projective
measurement with at most four outcomes then attains the optimum. In the
strict case, the constructed optimal POVM consists of four triplet effects
and the singlet projection. The paper~\cite{ZhuHayashi2018} used this
structure for universally Fisher-symmetric qubit tomography.
Our results show that the same closed formula for the optimal risk can apply
in cases with different minimum numbers of measurement outcomes.

\appendix

\section{Equivalence of real and complex local unbiasedness}
\label{app:real-complex}

Let \(F_1,F_2\) be any Hermitian tangent operators and
\(X_1,X_2\) any Hermitian first-moment operators. Set
\[
C=X_1+iX_2,\qquad
F_w=\frac{F_1-iF_2}{2},\qquad
F_{\bar w}=\frac{F_1+iF_2}{2}.
\]
The real response equations are
\[
\Tr(F_bX_a)=\delta_{ba},\qquad a,b=1,2.
\]
Write
\[
p=\Tr(F_1X_1),\quad q=\Tr(F_1X_2),\quad
r=\Tr(F_2X_1),\quad s=\Tr(F_2X_2).
\]
Because products of Hermitian matrices have real trace,
\(p,q,r,s\in\mathbb R\). Direct expansion gives
\begin{align}
\Tr(F_wC)&=\frac{p+s+i(q-r)}{2},
\label{eq:FwC-expand}\\
\Tr(F_{\bar w}C)&=\frac{p-s+i(q+r)}{2}.
\label{eq:FbarwC-expand}
\end{align}
Thus the four real response equations
\[
p=s=1,\qquad q=r=0
\]
are equivalent to
\[
\Tr(F_wC)=1,\qquad
\Tr(F_{\bar w}C)=0.
\]
Similarly,
\[
\Tr(\rho C)=\Tr(\rho X_1)+i\Tr(\rho X_2)=0
\]
is equivalent to the two real centering equations. Applying this
algebraic equivalence to \(F_j=E_j\) and \(X_j=X'_j\) gives
the whitened constraints in Eq.~\eqref{eq:complex-affine}.
For \(W=I_2\) with the choice \(G=I_2\), the constraints use
the original pair \(D_j,X_j\).

\section{Regularity for General Outcomes and Approximation by Finite Measurements}
\label{app:general-outcome}

We first show that the tangent integrals defining local unbiasedness
exist for every estimator with finite risk. We then give a sufficient
condition for these integrals to agree with the derivatives of the mean.
Finally, we use the tangent densities to approximate strategies on
general outcome spaces by strategies with finitely many outcomes.

\subsection{Square-integrable tangent densities}

For a POVM \(M\), let \(\tau\) denote its finite trace measure,
\[
\tau(E):=\operatorname{Tr}M(E),\qquad \tau(\Omega)=d.
\]

\begin{lemma}[Square-integrable tangent densities]
\label{lem:tangent-density}
Under the standing assumptions of Section~\ref{sec:complex}, let \(M\) be any POVM on a measurable outcome space and define \(\mu_0,\mu_b\) by Eq.~\eqref{eq:tangent-measures}. Then, for \(b=1,2\),
\[
\mu_b\ll\mu_0,
\qquad
h_b:=\frac{d\mu_b}{d\mu_0}\in L^2(\mu_0).
\]
In particular, the tangent integrals exist for every estimator with finite risk.
\end{lemma}

\begin{proof}
We use the SLD factorization $D_b=(L_b\rho+\rho L_b)/2$ to bound
the tangent density in terms of the reference density. We first
construct $L_b$ on the full Hilbert space, including for singular $\rho$.

Let \(Q\) be the orthogonal projection onto \(\ker\rho\). For any \(v\in\ker\rho\), the scalar function \(t\mapsto\langle v,\rho_{t e_b}v\rangle\) is nonnegative for positive and negative sufficiently small \(t\), vanishes at \(t=0\), and is differentiable there. Its derivative at zero must therefore vanish. Hence \(\langle v,D_bv\rangle=0\) for every \(v\in\ker\rho\), and polarization gives
\begin{equation}
QD_bQ=0.
\label{eq:QDQ}
\end{equation}

Equation~\eqref{eq:QDQ} is precisely the solvability condition for
the symmetric logarithmic derivative equation on the full Hilbert
space. In an eigenbasis of \(\rho\), with eigenvalues
\(\lambda_i\geq0\), the sum \(\lambda_i+\lambda_j\) vanishes
exactly when both indices belong to the kernel. The mixed entries
between the support and kernel need not vanish. Define a Hermitian
operator \(L_b\) by
\[
(L_b)_{ij}=\begin{cases}
\displaystyle\frac{2(D_b)_{ij}}{\lambda_i+\lambda_j},&\lambda_i+\lambda_j>0,\\[1ex]
0,&\lambda_i+\lambda_j=0.
\end{cases}
\]
The second case is consistent because Eq.~\eqref{eq:QDQ} forces the corresponding block of \(D_b\) to vanish. Thus, on the full Hilbert space,
\begin{equation}
D_b=\frac12(L_b\rho+\rho L_b).
\label{eq:SLD-factorization}
\end{equation}
No inverse of \(\rho\) on its kernel is used.

Since \(\tau(E)=\operatorname{Tr}M(E)\) is finite, the finite-dimensional Radon--Nikodym theorem gives a measurable positive operator-valued density \(F(x)\) such that
\[
M(E)=\int_E F(x)\,d\tau(x),
\qquad \operatorname{Tr}F(x)=1\quad\text{for }\tau\text{-almost every }x.
\]
Set \(p(x)=\operatorname{Tr}[\rho F(x)]\) and \(q_b(x)=\operatorname{Tr}[D_bF(x)]\). By Eq.~\eqref{eq:SLD-factorization},
\[
q_b(x)=\operatorname{Re}\operatorname{Tr}[\rho L_bF(x)].
\]
The Hilbert--Schmidt Cauchy--Schwarz inequality, applied to
\(A=F(x)^{1/2}\rho^{1/2}\) and \(B=F(x)^{1/2}L_b\rho^{1/2}\), yields
\begin{equation}
|q_b(x)|^2\leq p(x)\operatorname{Tr}[\rho L_bF(x)L_b].
\label{eq:pointwise-score-bound}
\end{equation}
In particular, \(q_b(x)=0\) wherever \(p(x)=0\), which proves \(\mu_b\ll\mu_0\). On the set where \(p>0\), the Radon--Nikodym derivative is \(h_b=q_b/p\). Integrating Eq.~\eqref{eq:pointwise-score-bound} gives
\begin{align*}
\int |h_b|^2\,d\mu_0
&=\int_{\{p>0\}}\frac{|q_b(x)|^2}{p(x)}\,d\tau(x)\\
&\leq\int\operatorname{Tr}[\rho L_bF(x)L_b] \,d\tau(x)\\
&=\operatorname{Tr}(\rho L_b^2)<\infty,
\end{align*}
where we used \(\int F\,d\tau=M(\Omega)=\id_d\). Thus \(h_b\in L^2(\mu_0)\). Since finite risk implies \(\hat\theta_j\in L^2(\mu_0)\), Cauchy--Schwarz ensures that all tangent integrals in Eq.~\eqref{eq:tangent-LU} are finite.
\end{proof}

\subsection{When tangent integrals give derivatives of the mean}
\label{app:mean-derivatives}

If \(\hat\theta_j\in L^1(\tau)\), the operator integral
\(A_j=\int_\Omega\hat\theta_j(x)M(dx)\) is bounded and
\[
\mathbb E_\theta[\hat\theta_j]=\Tr(\rho_\theta A_j),\qquad
\left.\frac{\partial}{\partial\theta_b}
\mathbb E_\theta[\hat\theta_j]\right|_{\theta=0}
=\Tr(D_b A_j)=\int_\Omega\hat\theta_j\,d\mu_b.
\]
The expectation is therefore finite near the reference point and
differentiable at zero. If \(\hat\theta_j\in L^1(\tau)\) for \(j=1,2\),
the two formulations of local unbiasedness agree.
The definition of \(\mathcal L_{\mathrm{gen}}\) does not require this
condition. If \(\rho\succ0\), then \(\mu_0\geq\lambda_{\min}(\rho)\tau\).
Since \(\tau(\Omega)=d<\infty\), finite risk then implies that both
components belong to \(L^1(\tau)\).

At a rank-deficient reference state, finite risk need not imply
$L^1(\tau)$ integrability. Let
\(Q\) be the projection onto \(\ker\rho\), and let
\(P=\id_d-Q\). On the countable outcome space
\(\{0,1,2,\ldots\}\), consider the POVM with effects
\[
N_0=P,\qquad N_n=\frac{Q}{n(n+1)}\quad(n\geq1).
\]
The effects sum to \(\id_d\), since
\(\sum_{n\geq1}1/[n(n+1)]=1\). Assign the estimator values
\(f(0)=(0,0)^{\mathsf T}\) and \(f(n)=(n,0)^{\mathsf T}\) for
\(n\geq1\). The reference probability is concentrated at outcome
\(0\), because \(\Tr(\rho Q)=0\). Hence the risk is zero. However,
writing \(\tau_N\) for the trace measure of this POVM, we have
\[
\int |f_1|\,d\tau_N
=\Tr Q\sum_{n=1}^{\infty}\frac{1}{n+1}=\infty.
\]
In fact, the partial sums of the operator integral of \(f_1\) are
\(Q\sum_{n=1}^{k}1/(n+1)\), so no bounded operator integral exists.
To see divergence of the expectation at nearby parameter values,
start with any differentiable local model \(\rho_\theta\) with
reference state \(\rho\). For \(\|\theta\|<1\) in its domain, set
\[
 \widetilde\rho_\theta=(1-\|\theta\|^2)\rho_\theta
                  +\|\theta\|^2\,Q/\Tr Q.
\]
This model has the same reference state and tangent operators.
For \(\theta\ne0\), it satisfies
\(\Tr(\widetilde\rho_\theta Q)\geq\|\theta\|^2>0\).
The expectation of \(f_1\) under \(\widetilde\rho_\theta\) is
therefore infinite, since it contains the positive multiple
\(\Tr(\widetilde\rho_\theta Q)\sum_{n\ge1}1/(n+1)\).

The same obstruction can occur for a locally unbiased strategy. If the
tangents are linearly independent over $\mathbb R$, choose a locally
unbiased strategy \((M^0,\hat\theta^0)\) with finitely many outcomes
by Proposition~\ref{prop:feasibility}. On the disjoint union of its outcome
space with that of the countable POVM $N$, use effects \(M_x^0/2\) and
\(N_n/2\), with estimator values \(2\hat\theta^0(x)\) and
\(f(n)\), respectively. The effects sum to \(\id_d\).
By Eq.~\eqref{eq:QDQ}, \(\Tr(D_bQ)=0\); consequently the second
branch contributes zero to the reference mean and to both tangent
responses. The first branch preserves the original mean and tangent
responses because the effects and estimator values have reciprocal
scaling factors. Thus Eq.~\eqref{eq:tangent-LU} holds. The risk is
\(2R_W(M^0,\hat\theta^0)<\infty\). The first estimator component has
an infinite integral with respect to \(\tau\) and infinite expectation under
\(\widetilde\rho_\theta\) for \(\theta\ne0\), by the divergent
second branch. The finite branch contributes a finite expectation
at each parameter value.

\subsection{Finite-outcome approximation}
\label{app:finite-fisher}
The square-integrable densities in Lemma~\ref{lem:tangent-density}
control the tangent responses under approximation in \(L^2(\mu_0)\).
This lets us correct the responses of the finite-outcome strategies
while keeping their risks close to the original risk.

\begin{lemma}[Finite-outcome approximation]
\label{lem:finite-approx}
Let \((M,\hat\theta)\) be a strategy on an arbitrary measurable outcome space.
Suppose it has finite risk and satisfies Eq.~\eqref{eq:tangent-LU}.
There exists a sequence of locally unbiased strategies
\((M_n,\hat\theta^{(n)})\), each with finitely many outcomes, such that
\[
R_W(M_n,\hat\theta^{(n)})\longrightarrow R_W(M,\hat\theta).
\]
Consequently,
\[
C_{\mathrm{opt}}(W)=C_{\mathrm{opt}}^{\mathrm{fin}}(W).
\]
The conclusion concerns equality of infima. It gives neither an exact
replacement for each strategy by one with finitely many outcomes nor
a uniform bound on the number of outcomes.
\end{lemma}

\begin{proof}
Because \(W\succ0\), the two estimator components belong to \(L^2(\mu_0)\). Choose finite-valued measurable vector functions \(f_n=(f_{1,n},f_{2,n})^{\mathsf T}\) such that
\begin{equation}
f_n\longrightarrow\hat\theta\quad\text{in }L^2(\mu_0;\mathbb R^2).
\label{eq:simple-L2}
\end{equation}
Let \(\{E_{n,k}\}_{k=1}^{K_n}\) be a finite measurable partition
of \(\Omega\) on whose cells \(f_n\) is constant, and denote its
value on \(E_{n,k}\) by \(v_{n,k}\). Define the finite
POVM \(M_n\) by its effects
\[
M_{n,k}:=M(E_{n,k}),\qquad k=1,\ldots,K_n.
\]
These effects are positive semidefinite and sum to \(\id_d\).

Define the centering vector and response matrix by
\begin{equation}
m_n:=\int f_n\,d\mu_0,
\qquad
(R_n)_{ba}:=\int f_{a,n}\,d\mu_b.
\label{eq:mn-Rn}
\end{equation}
The row index \(b\) labels the tangent measure, while the column
index \(a\) labels the estimator component. Thus \(R_n\) records
the response of the approximate estimator components to the two
tangent directions. The target response matrix for local
unbiasedness is the identity.
The \(L^2(\mu_0)\) convergence in Eq.~\eqref{eq:simple-L2} implies \(m_n\to0\). By Lemma~\ref{lem:tangent-density}, write \(d\mu_b=h_b\,d\mu_0\) with \(h_b\in L^2(\mu_0)\). Cauchy--Schwarz and Eq.~\eqref{eq:simple-L2} then imply
\[
(R_n)_{ba}\longrightarrow\int\hat\theta_a\,d\mu_b=\delta_{ba}.
\]
Hence \(R_n\to I_2\), so \(R_n\) is invertible for all sufficiently large \(n\).

For such \(n\), first note that \(\mu_0(\Omega)=1\) and
\(\mu_b(\Omega)=\Tr D_b=0\) for \(b=1,2\). Thus centering
\(f_n\) by \(m_n\) makes its mean zero at the reference point while
leaving its response matrix \(R_n\) unchanged. To correct the
response matrix, define the function
\begin{equation}
g_n:=R_n^{-\mathsf T}(f_n-m_n).
\label{eq:exact-correction}
\end{equation}
It has zero mean at the reference point, and its response in direction
\(b\) for component \(j\) is
\[
\int (g_n)_j\,d\mu_b
=\sum_{a=1}^2(R_n^{-\mathsf T})_{ja}(R_n)_{ba}
=(R_nR_n^{-1})_{bj}=\delta_{bj}.
\]
The function \(g_n\) is constant on the same partition as \(f_n\).
Assign to the finite outcome \(k\) the estimator value
\[
\hat\theta^{(n)}(k):=R_n^{-\mathsf T}(v_{n,k}-m_n).
\]
By the definition of the tangent measures in
Eq.~\eqref{eq:tangent-measures}, for \(b=0,1,2\) we have
\[
\sum_{k=1}^{K_n}\hat\theta^{(n)}(k)\mu_b(E_{n,k})
=\int g_n\,d\mu_b.
\]
These identities show that the finite-outcome strategy
\((M_n,\hat\theta^{(n)})\) is exactly locally unbiased. Its risk is
\begin{align*}
R_W(M_n,\hat\theta^{(n)})
&=\sum_{k=1}^{K_n}\hat\theta^{(n)}(k)^{\mathsf T}W
\hat\theta^{(n)}(k)\mu_0(E_{n,k})\\
&=\int g_n^{\mathsf T}Wg_n\,d\mu_0.
\end{align*}
Since \(R_n^{-\mathsf T}\to I_2\), \(m_n\to0\), and
\(f_n\to\hat\theta\) in \(L^2(\mu_0;\mathbb R^2)\), we also have
\[
g_n\longrightarrow\hat\theta
\quad\text{in }L^2(\mu_0;\mathbb R^2).
\]
Continuity of the squared norm induced by \(W\), together with the
risk identity above, gives
\[
R_W(M_n,\hat\theta^{(n)})\longrightarrow R_W(M,\hat\theta).
\]
The approximating strategies are exactly locally unbiased. Their risks
converge to that of any given strategy in \(\mathcal L_{\mathrm{gen}}\),
so \(C_{\mathrm{opt}}^{\mathrm{fin}}(W)\le
C_{\mathrm{opt}}(W)\). The reverse inequality follows because
\(\mathcal L_{\mathrm{gen}}\) includes strategies with finitely many outcomes.
\end{proof}

\paragraph{Fisher information and the number of outcomes.}
We now bound the number of outcomes needed to approach the infimum
for two parameters. For a finite POVM \(M\), let \(p_x\) be the
reference probability of outcome \(x\) and \(d_x\) the column of its
two derivatives. By Lemma~\ref{lem:tangent-density}, \(p_x=0\) implies
\(d_x=0\). Define the score \(s_x=d_x/p_x\) for \(p_x>0\) and \(s_x=0\)
otherwise. Write \(F_M=\sum_x p_xs_xs_x^{\mathsf T}\).

For any locally unbiased estimator \(f\), the response equation
\(\sum_x p_x f_x s_x^{\mathsf T}=I_2\) implies \(F_M\succ0\).
Indeed, a null vector of \(F_M\) would be orthogonal to every score
of positive probability and hence vanish. Expanding the squares gives
\[
 V_f-F_M^{-1}=\sum_xp_x(f_x-F_M^{-1}s_x)
                  (f_x-F_M^{-1}s_x)^{\mathsf T}\succeq0 .
\]
Conversely, whenever \(F_M\succ0\), the estimator \(F_M^{-1}s_x\)
has mean zero and unit response. It attains risk \(\Tr(WF_M^{-1})\).

To apply Yamagata's theorem to our local data, normalize
\(A_\theta\rho A_\theta\) to trace one, where
\(A_\theta=\exp(\sum_b\theta_b L_b/2)\) and \(L_b\) satisfies
Eq.~\eqref{eq:SLD-factorization}. This smooth model has the same
tangents since $\Tr D_b=0$, hence the same classical Fisher information
matrix for each fixed finite POVM.
For the full operator space, Ref.~\cite[Theorem~3]{YamagataSupport2026}
gives a rank-one POVM \(M'\) with at most \(d^2+2\) outcomes and
\(F_{M'}\succeq F_M\). Thus for any finite locally unbiased strategy
\((M,f)\), the score estimator for \(M'\) achieves
\[
 \Tr(WF_{M'}^{-1})\leq\Tr(WF_M^{-1})\leq R_W(M,f).
\]
Combining this comparison with Lemma~\ref{lem:finite-approx} proves
the stated bound, including for rank-deficient reference states.
\begin{remark}[Fixed finite parameter number]
\label{rem:finite-p}
Lemma~\ref{lem:finite-approx} extends to any fixed finite number
\(p\) of parameters under the same assumptions with \(W\succ0\)
of size \(p\times p\). Apply Lemma~\ref{lem:tangent-density} to each
direction. The response matrices of the finite approximations converge
to \(I_p\), so the same centering and inverse-transpose correction
give local unbiasedness and convergence in risk. This extension
concerns equality of infima only.
\end{remark}

\section{Proof of whitening}
\label{app:whitening}

Use the change of coordinates in Eq.~\eqref{eq:whitening} for a
real invertible \(G\) with \(W=G^{\mathsf T}G\). The map from
\((X_1,X_2)\) to \((X'_1,X'_2)\) is invertible. The response and
centering identities in Section~\ref{sec:weight} apply algebraically
to arbitrary Hermitian pairs; applying the inverse map shows that
this is a bijection of the original and transformed affine operator
domains. For physical strategies the estimator transformation and
its inverse likewise preserve local unbiasedness and the objective,
by the pointwise quadratic identity in Section~\ref{sec:weight}.

For the Nagaoka objective in the original coordinates, the two
terms transform as follows.
The quadratic term becomes the quadratic term at identity weight because
\[
\sum_{j=1}^2(X'_j)^2
=\sum_{a,b=1}^2(G^{\mathsf T}G)_{ab}X_aX_b
=\sum_{a,b=1}^2W_{ab}X_aX_b.
\]
For the commutator term,
\[
[X'_1,X'_2]=\det(G)[X_1,X_2],
\qquad
\sqrt{\det W}=|\det G|.
\]
The trace norm is homogeneous under multiplication by a real scalar,
so the weighted commutator term becomes exactly
\(\|\sqrt{\rho}\,i[X'_1,X'_2]\sqrt{\rho}\|_1\).
Hence the weighted Nagaoka objective is the objective at identity weight
in the whitened coordinates. For each of the optimal weighted risk and the
Nagaoka bound, the weighted infimum in the original model therefore
equals the infimum at identity weight in the transformed model.

This equality gives the cone identities for arbitrary positive definite weights in
Theorem~\ref{thm:complex-programs}. It also permits the block
argument of Theorem~\ref{thm:block} in the transformed coordinates:
a projection commutes with both \(D_1,D_2\) if and only if it
commutes with both \(E_1,E_2\), since the tangent transformation is
invertible.

\section{SEP reconstruction from a normalized moment matrix}
\label{app:tight-sep}

\subsection{Construction of the finite-outcome strategy}

\begin{lemma}[Finite-outcome reconstruction from a normalized separable moment matrix]
\label{lem:sep-reconstruction}
Let
\[
Y(C,B)=\begin{pmatrix}\id_d&C\\C^\dagger&B\end{pmatrix}
\in\SEP(2,d).
\]
Then there exist a finite family of positive operators \(M_k\),
complex numbers \(\eta_k\), and a positive semidefinite operator
\(Q_\infty\) such that
\[
\sum_k M_k=\id_d,\qquad
\sum_k\eta_kM_k=C,\qquad
\sum_k|\eta_k|^2M_k=B-Q_\infty.
\]
In particular, the \(M_k\) form a POVM with finitely many outcomes. If \(C\)
satisfies the constraints on local unbiasedness, the reconstructed
POVM with estimator values \(\eta_k\) satisfies the same constraints,
and its cost is no larger than \(\Tr(\rho B)\).
\end{lemma}

\begin{proof}
By the definition of the finite-dimensional separable cone, write
\(Y\) as a finite sum of product positive operators. Spectrally
decomposing each positive operator on the auxiliary two-dimensional
factor and absorbing its eigenvalue into the other factor gives a
finite decomposition
\begin{equation}
Y=\sum_k a_ka_k^\dagger\otimes Q_k,
\qquad
a_k=\begin{pmatrix}\alpha_k\\\beta_k\end{pmatrix},
\qquad Q_k\succeq0.
\label{eq:SEP-decomp}
\end{equation}
Comparing the three blocks yields
\[
\id_d=\sum_k|\alpha_k|^2Q_k,\qquad
C=\sum_k\alpha_k\overline{\beta_k}Q_k,\qquad
B=\sum_k|\beta_k|^2Q_k.
\]
Collect the terms with \(\alpha_k=0\) into
\[
Q_\infty:=\sum_{\alpha_k=0}|\beta_k|^2Q_k\succeq0.
\]
For every term with \(\alpha_k\ne0\), define
\begin{equation}
M_k:=|\alpha_k|^2Q_k,
\qquad
\eta_k:=\frac{\overline{\beta_k}}{\overline{\alpha_k}}.
\label{eq:SEP-physical-map}
\end{equation}
Then \(\eta_kM_k=\alpha_k\overline{\beta_k}Q_k\) and
\(|\eta_k|^2M_k=|\beta_k|^2Q_k\). The block identities therefore
become
\[
\sum_{\alpha_k\ne0}M_k=\id_d,\qquad
\sum_{\alpha_k\ne0}\eta_kM_k=C,\qquad
\sum_{\alpha_k\ne0}|\eta_k|^2M_k=B-Q_\infty.
\]
These are precisely the POVM normalization and the first and second
moment identities. Since \(Q_\infty\succeq0\) and \(\rho\succeq0\),
\[
\Tr[\rho(B-Q_\infty)]\le\Tr(\rho B).
\]
The affine constraints on local unbiasedness depend on the first moment
\(C\), which is unchanged. This proves the lemma.
\end{proof}

\subsection{Role of the reconstruction slack}
The terms with vanishing first auxiliary component contribute only
to the second moment. Removing their contribution $Q_\infty\succeq0$
preserves normalization and the first moment and cannot increase the
cost. Exact realization of the specified second moment requires more.
Appendix~\ref{app:attainment} shows that $Q_\infty=0$ at an optimal
separable moment matrix when $\rho\succ0$.

This reconstruction supplies the reverse comparison in the SEP part of
the proof of Theorem~\ref{thm:complex-programs}.

\section{PPT trace-norm identity}
\label{app:nh-ppt}

This appendix proves the identity for the infimum at fixed first moments
used in the PPT part of Theorem~\ref{thm:complex-programs}. Here \(X_1,X_2\) denote
the whitened Hermitian pair \(X'_1,X'_2\) for the fixed choice of \(G\),
satisfying the real affine constraints equivalent to \(\mathcal A_W(C)\).
Set
\[
C=X_1+iX_2,\qquad S=X_1^2+X_2^2,\qquad K=i[X_1,X_2].
\]
Then \(C^\dagger C=S+K\) and \(CC^\dagger=S-K\). For the normalized
moment matrix
\[
Y(C,B)=\begin{pmatrix}\id_d&C\\C^\dagger&B\end{pmatrix},
\]
the Schur complements of \(Y(C,B)\) and \(Y(C,B)^{\Gamma_1}\) give
\begin{equation}
Y(C,B)\in\PPT(2,d)
\iff B\succeq S+K,\quad B\succeq S-K.
\label{eq:app-PPT-equiv}
\end{equation}
Writing \(T=B-S\), the two constraints are exactly
\(T\succeq K\) and \(T\succeq-K\), and the objective is
\(\Tr(\rho S)+\Tr(\rho T)\). We now prove directly that
\begin{equation}
\inf_{T=T^\dagger,\;T\succeq K,\;T\succeq-K}\Tr(\rho T)
=\left\|\sqrt{\rho}K\sqrt{\rho}\right\|_1.
\label{eq:app-trace-variational}
\end{equation}

Let \(\mathcal S=\operatorname{supp}\rho\) and
\[
A=\sqrt{\rho}K\sqrt{\rho},\qquad
X=\sqrt{\rho}T\sqrt{\rho},
\]
regarded as operators on \(\mathcal S\). If \(T\succeq\pm K\),
then
\[
X-A\succeq0,\qquad X+A\succeq0.
\]
In particular, \(X\succeq0\), since it is the average of these
two positive semidefinite operators. Let \(P_+\), \(P_-\), and
\(P_0\) be the spectral projections of \(A\) corresponding to
its positive, negative, and zero spectra, respectively. Since
the trace of a product of two positive semidefinite operators is
nonnegative, \(X-A\succeq0\), \(X+A\succeq0\), and \(X\succeq0\)
give
\[
\Tr_{\mathcal S}(P_+X)\ge\Tr_{\mathcal S}(P_+A),\qquad
\Tr_{\mathcal S}(P_-X)\ge-\Tr_{\mathcal S}(P_-A),\qquad
\Tr_{\mathcal S}(P_0X)\ge0.
\]
Since \(P_++P_-+P_0=I_{\mathcal S}\), summing these inequalities
yields
\[
\Tr(\rho T)=\Tr_{\mathcal S}X
\ge\Tr_{\mathcal S}(P_+A)-\Tr_{\mathcal S}(P_-A)
=\Tr_{\mathcal S}|A|=\|A\|_1.
\]
This proves the lower bound, including when \(\rho\) is singular.

For the reverse inequality, the choice \(X=|A|\) satisfies the
compressed inequalities on \(\mathcal S\). When \(\rho\) is singular,
however, this compression does not control the support--kernel or
kernel--kernel blocks of \(T\pm K\). Lifting \(X=|A|\) to the full
space need not give a $T$ satisfying both $T\succeq K$ and $T\succeq-K$.
We construct operators on the full space satisfying both inequalities whose
costs approach the lower bound.
For \(\varepsilon>0\), set
\[
\rho_\varepsilon=\rho+\varepsilon I_d,\qquad
A_\varepsilon=\sqrt{\rho_\varepsilon}
K\sqrt{\rho_\varepsilon},\qquad
T_\varepsilon=\rho_\varepsilon^{-1/2}
|A_\varepsilon|\rho_\varepsilon^{-1/2}.
\]
Since \(\rho_\varepsilon\succ0\) and
\(|A_\varepsilon|\succeq\pm A_\varepsilon\), congruence
by \(\rho_\varepsilon^{-1/2}\) on the full space shows that
\(T_\varepsilon\succeq K\) and
\(T_\varepsilon\succeq-K\). Also \(T_\varepsilon\succeq0\).
We evaluate the cost with the original \(\rho\). Because
\(T_\varepsilon\succeq0\) and \(\rho_\varepsilon-\rho=\varepsilon I_d\),
we obtain
\[
\Tr(\rho T_\varepsilon)
\le\Tr(\rho_\varepsilon T_\varepsilon)
=\Tr|A_\varepsilon|=\|A_\varepsilon\|_1.
\]
Let \(A_{\mathrm{full}}=\sqrt{\rho}K\sqrt{\rho}\) now denote
an operator on \(\mathcal H\). It is the extension of \(A\)
by zero on \(\mathcal S^\perp\), so
\(\|A_{\mathrm{full}}\|_1=\|A\|_1\).
As \(\varepsilon\downarrow0\), continuity of the positive square
root gives \(A_\varepsilon\to A_{\mathrm{full}}\) on the full
space. By continuity of the trace norm,
\(\|A_\varepsilon\|_1\to\|A_{\mathrm{full}}\|_1=\|A\|_1\).
Thus the infimum is no larger than \(\|A\|_1\), proving
Eq.~\eqref{eq:app-trace-variational}. The argument establishes an
infimum identity; it does not assert that the infimum is attained when
\(\rho\) is rank deficient.

This proves the identity for the infimum at fixed $C$ in the PPT part of
Theorem~\ref{thm:complex-programs}. The outer infimum ranges over
all $C$ satisfying $\mathcal A_W(C)$.

\section{Common blocks and preservation of local statistical data}

\subsection{Proof of tightness for models with common blocks}
\label{app:block-proof}

Fix the whitened coordinates associated with a choice of $G$ in
Eq.~\eqref{eq:W-G}. To prove the theorem, it suffices to show
$\mathcal V_W(\SEP(2,d))\leq\mathcal V_W(\PPT(2,d))$;
the reverse inequality follows from cone inclusion. Starting from
a moment matrix satisfying the PPT program constraints, we first
pinch the quantum subsystem while preserving those constraints and
the cost, then apply the low-dimensional
criterion in each sector, and finally embed the resulting separable
operators into the original quantum space.

Let $Y$ satisfy the PPT program constraints and define the pinching map
\begin{equation}
\mathcal P(A):=\sum_sP_sAP_s,
\qquad
\widetilde Y:=(\operatorname{id}_2\otimes\mathcal P)(Y).
\label{eq:block-pinching}
\end{equation}
Pinching is completely positive and commutes with partial transpose
on the auxiliary subsystem, so both positivity conditions are preserved.
Since $\mathcal P(\id_d)=\id_d$, the normalized upper left block is
unchanged.

The map $\mathcal P$ is self-adjoint for the trace pairing.
The whitened tangent operators are linear combinations of $D_1,D_2$,
so they also commute with every $P_s$. Write $E_w,E_{\bar w}$
for their Wirtinger combinations. Since $\rho,E_w,E_{\bar w}$
are fixed by $\mathcal P$,
\begin{align}
\Tr[\rho\,\mathcal P(C)]&=\Tr(\rho C),\\
\Tr[E_w\,\mathcal P(C)]&=\Tr(E_wC),\\
\Tr[E_{\bar w}\,\mathcal P(C)]&=\Tr(E_{\bar w}C),\\
\Tr[\rho\,\mathcal P(B)]&=\Tr(\rho B).
\end{align}
Thus all globally coupled affine equations and the objective are unchanged.

Because the projections form a finite orthogonal resolution of the
identity, the Hilbert space decomposes as the orthogonal direct sum
\[
\mathcal H=\bigoplus_s\mathcal H_s,
\qquad \mathcal H_s=P_s\mathcal H.
\]
Each sector is equipped with its inherited inner product, and the
canonical inclusion \(J_s:\mathcal H_s\to\mathcal H\) is an
isometry.

After pinching, omit any sectors of rank zero and write
\[
\widetilde Y=\bigoplus_sY_s,
\qquad
d_s=\operatorname{rank}P_s\le3.
\]
Each \(Y_s\) is positive semidefinite because it is a diagonal
block of \(\widetilde Y\succeq0\). Likewise,
\(Y_s^{\Gamma_1}\succeq0\), since it is the corresponding diagonal
block of \(\widetilde Y^{\Gamma_1}\succeq0\). Thus
\(Y_s\in\PPT(2,d_s)\) for every sector.
Each sector matrix $Y_s$ acts on
$\mathbb C^2\otimes\mathcal H_s$, and its upper left block is
$I_{\mathcal H_s}$. By the Peres--Horodecki criterion,
Eq.~\eqref{eq:PPT=SEP-lowdim}, each $Y_s$ is separable on
$\mathbb C^2\otimes\mathcal H_s$. Write
$Y_s=\sum_k A_{sk}\otimes Q_{sk}$, where
$A_{sk}\succeq0$ acts on $\mathbb C^2$ and $Q_{sk}\succeq0$ acts on
$\mathcal H_s$. Embedding these decompositions gives
\[
\widetilde Y=\sum_{s,k} A_{sk}\otimes(J_s Q_{sk}J_s^\dagger).
\]
Each embedded second factor is positive semidefinite on $\mathcal H$,
so $\widetilde Y\in\SEP(2,d)$. Every moment matrix allowed by the PPT
program thus yields one in the SEP program with the same affine data
and cost. Taking infima gives $\mathcal V_W(\SEP(2,d))\le\mathcal V_W(\PPT(2,d))$.
The reverse inequality follows from $\SEP(2,d)\subseteq\PPT(2,d)$.
The optimal values in the chosen whitened coordinates are therefore
equal; Theorem~\ref{thm:complex-programs} identifies these values
with $\Ct(W)$ and $\Cn(W)$ in the original coordinates.

\subsection{Preservation of local data under compression and embedding}
\label{app:block-local-data}
The cone comparison above proves the theorem. The following channel
description shows how the same reduction transports POVMs while
preserving their reference and tangent measures. It also gives the
sector form of the coupled moment optimization.
Transporting the measurements requires only the projections \(P_s\)
and the pinching map \(\mathcal P\) defined above, regardless of the
block dimensions. The restriction to blocks of dimension at most three
enters only in the proof of cone equality.

Let \(\mathcal A_{\mathrm{red}}=\bigoplus_s\mathcal L(\mathcal H_s)\)
carry the trace \(\Tr_{\mathrm{red}}(A_s)_s=\sum_s\Tr A_s\).
Using the inclusions \(J_s\) above, define
\[
\Phi(A)=(J_s^\dagger A J_s)_s,\qquad
\Psi((A_s)_s)=\sum_sJ_sA_sJ_s^\dagger.
\]
Both maps are completely positive and trace preserving with respect
to these traces: compression and isometric embedding are completely
positive, and \(\sum_sJ_sJ_s^\dagger=I_d\),
\(J_s^\dagger J_s=I_{\mathcal H_s}\) give trace preservation.
They also preserve the respective units. Orthogonality gives
\(\Phi\Psi=\operatorname{id}_{\mathcal A_{\mathrm{red}}}\) and
\(\Psi\Phi=\mathcal P\). Their trace adjoints have the exact
directions \(\Phi^*=\Psi\) and \(\Psi^*=\Phi\).
In particular, with \(\rho_{\mathrm{red}}=\Phi(\rho)\) and
\(D_{a,\mathrm{red}}=\Phi(D_a)\),
\[
\Psi(\rho_{\mathrm{red}})=\rho,\qquad
\Psi(D_{a,\mathrm{red}})=D_a\quad(a=1,2).
\]
This is sufficiency for the first-order local data. It does not
require, or imply, recovery of the entire state family in a
neighborhood of the estimation point. On POVMs the directions are
contravariant: a reduced POVM \(N\) lifts to \(\Phi^*(N)=\Psi(N)\),
whereas an original POVM \(M\) induces \(\Psi^*(M)=\Phi(M)\).
For each \(A\in\{\rho,D_1,D_2\}\) and each measurable outcome set
\(E\) of the corresponding POVM, trace adjointness and recovery of
\(A\) give
\[
\begin{aligned}
\Tr[A\Psi(N(E))]
  &=\Tr_{\mathrm{red}}[\Phi(A)N(E)],\\
\Tr_{\mathrm{red}}[\Phi(A)\Phi(M(E))]
  &=\Tr[(\Psi\Phi)(A)M(E)]=\Tr[AM(E)].
\end{aligned}
\]
For \(A=\rho\) these are equalities of reference probabilities. For
\(A=D_1,D_2\) they give equality of the tangent measures. The risk
and the conditions for local unbiasedness in Eq.~\eqref{eq:tangent-LU}
are therefore preserved in either direction with the same estimator.

For moment matrices set \(C_s=J_s^\dagger C J_s\),
\(B_s=J_s^\dagger B J_s\), and
\(Y_{\mathrm{red}}=(Y(C_s,B_s))_s\).
Compression maps the upper left unit to \((I_{\mathcal H_s})_s\);
embedding maps it back to \(I_d\). Applying either map on the
quantum factor preserves positivity, commutes with \(\Gamma_1\),
and maps each positive product factor to a positive product factor.
Both maps therefore preserve membership in the PSD, PPT and SEP cones,
where the reduced cone is defined sectorwise. With
\(E_{w,s}=J_s^\dagger E_wJ_s\) and
\(E_{\bar w,s}=J_s^\dagger E_{\bar w}J_s\), the reduced centering
and response constraints are
\[
\sum_s\Tr(\rho_s C_s)=0,\qquad
\sum_s\Tr(E_{w,s}C_s)=1,\qquad
\sum_s\Tr(E_{\bar w,s}C_s)=0 ,
\]
where \(\rho_s=J_s^\dagger\rho J_s\). The objective is
\(\sum_s\Tr(\rho_s B_s)\), minimized over the entire collection
of blocks subject to these global constraints. The two channel
maps recover the pinching and reassembly argument for any
common blocks satisfying the theorem's assumptions. The recovery
map \(\Psi\) is defined by the block embeddings, so it is CPTP
and recovers the local data even when \(\rho\) is singular.

Schur--Weyl symmetry is one way to obtain common blocks, rather than
an assumption of this argument. For the two-copy qubit model, its
triplet--singlet decomposition is exactly the \(3+1\) splitting in
Eq.~\eqref{eq:3plus1}. In general Schur--Weyl decompositions also
contain multiplicity factors; discarding and restoring a fixed
multiplicity state is an additional reduction, not the block
pinching defined here; see Ref.~\cite{ZhangHayashiSW2026} for the
finite-copy reduction of both precision bounds under full rank. Neither such symmetry nor a multiplicity
factorization is needed for Theorem~\ref{thm:block}.

\section{Proof of finite-outcome attainment}
\label{app:attainment}

Fix \(W\succ0\) and the whitened coordinates associated with a choice of
\(G\) satisfying Eq.~\eqref{eq:W-G}. Assume \(\rho\succ0\) and that the
tangent operators are linearly independent over $\mathbb R$. To prove
Theorem~\ref{thm:attainment}, we must construct a locally unbiased strategy
that attains \(C_{\mathrm{opt}}(W)\) with finitely many outcomes.
By Theorem~\ref{thm:complex-programs}, this optimal weighted risk equals
\(\mathcal V_W(\SEP(2,d))\). We first show that the SEP program has a
minimizer and then realize its first and second moments by a strategy
with finitely many outcomes.

Proposition~\ref{prop:feasibility} provides a locally unbiased strategy
with finitely many outcomes. Its whitened moment matrix satisfies the SEP
program constraints by Eq.~\eqref{eq:physical-SEP}. Choose a finite
$\Lambda$ at least as large as the cost of this strategy.

For every pair in the SEP program with $\Tr(\rho B)\le\Lambda$, the normalized
moment matrix \(Y=Y(C,B)\) is positive semidefinite. In particular,
\(B\succeq0\), and full rank of \(\rho\) gives
\[
\lambda_{\min}(\rho)\Tr B
\le\Tr(\rho B)\le\Lambda.
\]
This lower bound on \(\rho\) controls the trace of the positive
second-moment block whenever $\Tr(\rho B)\le\Lambda$. Since
the upper left block of \(Y\) is \(\id_d\),
\[
\Tr Y=d+\Tr B
\le d+\frac{\Lambda}{\lambda_{\min}(\rho)}.
\]
For a positive semidefinite matrix, its Frobenius norm is bounded
by its trace. Hence
\[
\|Y\|_F\le\|Y\|_1=\Tr Y
\le d+\frac{\Lambda}{\lambda_{\min}(\rho)},
\]
so the entire moment matrix, including both \(B\) and \(C\), is
bounded. The affine constraints, including the fixed upper left
block, and the objective sublevel condition define closed sets.
The SEP cone is also closed. Its trace-one base is compact because
it is the convex hull of the compact set of pure product projectors
in finite dimensions. The trace determines the scaling factor, so
the cone over this compact base is closed. Thus the cost sublevel
set is compact. The continuous linear objective therefore
attains its minimum at an optimal normalized moment matrix
\(Y^\star=Y(C^\star,B^\star)\).

Apply Lemma~\ref{lem:sep-reconstruction} to \(Y^\star\). It gives a
finite-outcome POVM and complex estimator with first moment
\(C^\star\) and second moment
\(B^\star-Q_\infty\), where \(Q_\infty\succeq0\). The second use of full rank is to make the reconstruction slack
strictly costly. If \(Q_\infty\ne0\), then positive definiteness of
\(\rho\) implies
\[
\Tr(\rho Q_\infty)>0.
\]
The reconstructed physical moment matrix is separable, preserves
all affine constraints because its first moment is still
\(C^\star\), and has strictly smaller objective than
\(Y^\star\). This contradicts optimality. Therefore
\(Q_\infty=0\), and the reconstruction realizes both
\(C^\star\) and \(B^\star\) exactly. Splitting each complex estimator value into its real and imaginary parts
gives a locally unbiased estimator \(\hat\phi^\star\) on this finite
POVM in the whitened coordinates, since \(C^\star\) satisfies
Eq.~\eqref{eq:complex-affine}. By Eq.~\eqref{eq:complex-cost} and
Theorem~\ref{thm:complex-programs}, its quadratic cost is
\[
\Tr(\rho B^\star)=\mathcal V_W(\SEP(2,d))
=C_{\mathrm{opt}}(W).
\]
Undoing the whitening by setting \(\hat\theta^\star=G^{-1}\hat\phi^\star\)
preserves local unbiasedness and this cost as the original weighted risk,
by Eq.~\eqref{eq:whitening} and the cost identity in
Section~\ref{sec:weight}. This proves Theorem~\ref{thm:attainment}.

\paragraph{Sharpness of the qutrit bound in Corollary~\ref{cor:nagaoka-attainability}.}
Use the displayed tangents following that corollary and the affine model
$\rho_\theta=I_3/3+\sum_a\theta_aD_a$ near zero. Take $G=I_2$ and put
\[
 C_0=\begin{pmatrix}0&2&0\\1&0&1\\0&1/2&0\end{pmatrix},\qquad
 q(C)=\|C^\dagger e_1\|^2+\|Ce_2\|^2+\|Ce_3\|^2 ,
\]
where the $e_j$ are standard basis vectors.
Directly, $\Tr C_0=0$, $\Tr(D_1C_0)=1$ and $\Tr(D_2C_0)=i$.
For any finite locally unbiased strategy, bound the first diagonal
entry of $B$ by that of $CC^\dagger$ and the other two by those of
$C^\dagger C$, using \eqref{eq:PPT-schur}. This gives
\[
 3R_{I_2}(M,\hat\theta)=\Tr B\ge q(C)=37/4+q(C-C_0).
\]
Indeed, the cross term is $2\operatorname{Re}\Tr[H^\dagger(C-C_0)]$
with $H=(57D_1+17iD_2)/8$, so it vanishes by the responses.

At risk $37/12$, $q(C-C_0)=0$, so $C$ agrees with $C_0$ in row one
and columns two and three. Each of the three diagonal inequalities
is also an equality. Refine the effects into $vv^\dagger$, retaining
the original label and complex estimate $z$ of each outcome. In the identity
\[
 B-C^\dagger C=\sum_v(zI-C)^\dagger vv^\dagger(zI-C)
\]
and its counterpart with $(z,C)$ replaced by $(\bar z,C^\dagger)$,
each diagonal entry is a sum of squares. Thus every piece satisfies
\[
 v^\dagger(C_0-zI)e_j=0\quad(j=2,3),\qquad
 v^\dagger(C_0^\dagger-\bar z I)e_1=0.
\]
Thus $v^\dagger$ is proportional to $l(z)=(z^2-1/2,2z,2)$ and
$\bar z(z^2-1/2)=4z$. For $z\ne0$, division by $z$ gives
$|z|^2-4=\bar z/(2z)$, so $z$ is real or purely imaginary.
Merging pieces with the same estimate gives
$M_z=w_z l(z)^\dagger l(z)$. The possible estimates and weights are
\[
 \begin{array}{c|ccc}
 z&0&\pm\sqrt{9/2}&\pm i\sqrt{7/2}\\\hline
 w_z\ \text{(each)}&4/21&1/48&1/112 .
 \end{array}
\]
To see that the weights are forced, allow zeros. Entry $(2,3)$ of
$\sum_z M_z=I_3$ gives equal weights within each opposite pair.
For the three column totals $a,b,c$, entries $(3,3),(1,3),(2,2)$ give
$4(a+b+c)=1$, $-a+8b-8c=0$ and $18b+14c=1$, yielding the table.
Substitution verifies completeness, $\sum_z zM_z=C_0$ and risk $37/12$.
Each original label carries only one estimate. Since all five weights
are positive, every optimal strategy needs at least five outcomes.
\section{Two-copy Nagaoka bound and optimal measurements for real qubits}
\label{app:real-qubit-optimization}

We express the normalized risk bound as the maximum of quadratic
minima over a three-dimensional ball. A pole gives the closed formula,
and an interior maximizer gives commuting moments. We use these
observations to prove three results. Theorem~\ref{thm:weighted-nagaoka}
evaluates the bound for arbitrary weights.
Theorem~\ref{thm:real-qubit-diagonal} reduces the diagonal case to
one variable. Theorem~\ref{thm:real-qubit-optimal-measurement} gives
the outcome counts for optimal measurements. The proofs conclude in
Appendices~\ref{subsec:proof-weighted-nagaoka},
\ref{subsec:proof-diagonal-nagaoka} and
\ref{subsec:real-qubit-measurement-proof}, respectively.

\subsection{Common setup for the three proofs}
\label{subsec:real-qubit-reduction}

We evaluate the two-copy Nagaoka bound for the canonical real qubit
model \eqref{eq:real-qubit-model} and the weight
\eqref{eq:real-qubit-weight}. We minimize the Nagaoka objective over
Hermitian first moments $X_1,X_2$. With $R,T_1,T_2$ the two-copy
reference state and tangents in \eqref{eq:two-copy-data}, the constraints
are $\Tr(RX_a)=0$ and $\Tr(T_bX_a)=\delta_{ba}$. The range
$0\le r<1$ in \eqref{eq:real-qubit-model} gives $R\succ0$.

By homogeneity, we compute the bound for $W/w_\perp$ and multiply
by $w_\perp$ at the end. With $\chi=c/w_\perp$ and
$\delta=\sqrt{\det W}/w_\perp$ as in
Section~\ref{subsec:real-qubit-precision}, the factor
$G=\left(\begin{smallmatrix}1&\chi\\0&\delta\end{smallmatrix}\right)$
satisfies $G^{\mathsf T}G=W/w_\perp$. Throughout this appendix
$A=X_1+\chi X_2$ and $B=\delta X_2$ denote the transformed
first moments. The normalized objective is
\begin{equation}
 \Tr[R(A^2+B^2)]+\|i\sqrt R[A,B]\sqrt R\|_1.
 \label{eq:app-weighted-objective}
\end{equation}
To prove convexity before reducing the space of first moments, we
use the support formula for the trace norm. It writes the objective
as a maximum over Hermitian contractions $U$. With
$Z=\sqrt R(A+iB)\sqrt R$, the quadratic objective for a fixed $U$
has the form
\[
 \tfrac12\Tr[(I+U)Z^\dagger R^{-1}Z]
 +\tfrac12\Tr[(I-U)Z R^{-1}Z^\dagger].
\]
Indeed, $Z^\dagger R^{-1}Z$ and $Z R^{-1}Z^\dagger$ are respectively
$\sqrt R(A^2+B^2\pm i[A,B])\sqrt R$.
Each summand is convex in the pair, so the maximum is convex. Copy
exchange and entrywise complex conjugation preserve both the trace constraints
and \eqref{eq:app-weighted-objective}. Averaging therefore reduces the
problem to real symmetric first moments with separate triplet and
singlet blocks.

With $p,q,m$ as in Section~\ref{subsec:real-qubit-precision}, put
$h=\sqrt m=s_r/2$. In the triplet--singlet basis
$(|00\rangle,|\Psi^+\rangle,|11\rangle,|\Psi^-\rangle)$,
where $|\Psi^\pm\rangle=(|01\rangle\pm|10\rangle)/\sqrt2$,
the data of Eq.~\eqref{eq:two-copy-data} for the canonical model are
\begin{equation}
 \label{eq:real-qubit-local-data}
 R=\operatorname{diag}(p^2,m,q^2,m),\qquad
 T_1=\frac{1}{\sqrt2}\begin{pmatrix}
 0&p&0&0\\p&0&q&0\\0&q&0&0\\0&0&0&0
 \end{pmatrix},\qquad
 T_2=\operatorname{diag}(p,-r/2,-q,-r/2).
\end{equation}
To encode each response in a single matrix entry of $Z$, rotate
the triplet basis to
\[
 e_1=(|00\rangle+|11\rangle)/\sqrt2,\qquad
 e_2=|\Psi^+\rangle,\qquad e_3=(|00\rangle-|11\rangle)/\sqrt2 .
\]
Keep $s=|\Psi^-\rangle$ for the singlet. In the ordered basis
$(e_1,e_2,e_3,s)$, the indices $1,2,3$ refer to these rotated
triplet vectors. For $i,j\in\{1,2,3,s\}$ set $e_s=s$ and write
$E_{ii}=|e_i\rangle\langle e_i|$ and
$E_{ij}=|e_i\rangle\langle e_j|+|e_j\rangle\langle e_i|$ for $i\ne j$.
The normalized tangents are
\[
 R^{-1/2}T_1R^{-1/2}=E_{12}/h,\qquad
 R^{-1/2}T_2R^{-1/2}=(E_{13}-rI)/(2m).
\]
The local unbiasedness equations give $\Tr[R(A+iB)]=0$ and
$\Tr[T_j(A+iB)]=G_{1j}+iG_{2j}$. Using the normalized tangents in these
equations yields the following constraints on the complex symmetric
matrix $Z$:
\begin{equation}
 \Tr Z=0,\qquad Z_{12}=x:=h/2,\qquad Z_{13}=y:=m(\chi+i\delta).
 \label{eq:response-entries}
\end{equation}
The fixed entries $x,y$ encode the two responses, while the trace condition
determines the singlet entry from the three triplet diagonal entries.
In this basis, the complex symmetric block-diagonal matrices satisfying
\eqref{eq:response-entries} are exactly
\begin{equation}
 Z=\begin{pmatrix}
 \xi_1&x&y&0\\
 x&\xi_2&\xi_4&0\\
 y&\xi_4&\xi_3&0\\
 0&0&0&-\xi_1-\xi_2-\xi_3
 \end{pmatrix}.
 \label{eq:free-coordinates}
\end{equation}
The three triplet diagonal entries and the $(2,3)$ entry give
four complex coordinates $\xi=(\xi_1,\xi_2,\xi_3,\xi_4)^{\mathsf T}$.

For $n=(u,v,w)$, let $U(n)$ have triplet entries $iu,iv,iw$ at
$(1,2),(1,3),(2,3)$, respectively, with conjugate entries below the
diagonal and zero entries elsewhere. Write $K=\sqrt R[A,B]\sqrt R$ and
$\mathbf k=(K_{12},K_{13},K_{23})$. Here $K$ is real skew-symmetric
and vanishes on the singlet. On the triplet, $iK$ has eigenvalues
$0,\pm\|\mathbf k\|_2$, so $\|iK\|_1=2\|\mathbf k\|_2$. Define
\begin{equation}
 q_n(Z)=\Tr[(I+U(n))Z^\dagger R^{-1}Z]
       =\Tr[R(A^2+B^2)]+2n\cdot\mathbf k,
 \qquad g_r(n)=\min_Z q_n(Z).
 \label{eq:quadratic-support}
\end{equation}
The minimum is over the free coordinates in
\eqref{eq:free-coordinates} at fixed $r$ and $W$. The dependence of
$g_r$ on $W$ through the fixed response $y$ is suppressed in the
notation. The identity for $q_n$ uses that the real part of
$Z^\dagger R^{-1}Z$ is real symmetric.
The eigenvalues of the triplet restriction of $U(n)$ are
$0,\pm\|n\|_2$, so $I+U(n)\succeq0$ for $\|n\|_2\le1$. Thus $q_n$ is
the squared Frobenius norm of $R^{-1/2}Z(I+U(n))^{1/2}$. As $\xi$ varies,
this matrix ranges over a closed affine subspace, so the minimum
exists. Maximizing the linear term in $n$ gives
$\max_{\|n\|_2\le1}2n\cdot\mathbf k=2\|\mathbf k\|_2$ by
Cauchy--Schwarz. Thus maximizing $q_n(Z)$ over the unit ball
recovers the normalized Nagaoka objective.

\begin{lemma}[Dual maximum]
\label{lem:ball}
The function $g_r$ is concave on the ball, and
\begin{equation}
 \frac{\Cn^{(2)}(W)}{w_\perp}
 =\min_Z\max_{\|n\|_2\le1} q_n(Z)
 =\max_{\|n\|_2\le1}\min_Z q_n(Z)
 =\max_{\|n\|_2\le1} g_r(n).
 \label{eq:real-qubit-dual-max}
\end{equation}
The minimum over $Z$ and the maximum of $g_r$ are attained.
\end{lemma}
\begin{proof}
The support formula above gives the first equality. Since $R\succ0$
and $G$ is invertible, the positive quadratic term of
\eqref{eq:app-weighted-objective} is coercive. Thus
$\max_{\|n\|_2\le1}q_n(Z)$ attains its minimum at some $Z_*$ on the
nonempty closed affine set \eqref{eq:free-coordinates}. Call an
$n$ in the unit ball active if $q_n(Z_*)$ equals the maximum at $Z_*$.
Since $q_n(Z_*)$ is continuous and affine in $n$, the active
directions form a nonempty compact convex set.

For each active $n$, take the gradient of $q_n$ at $Z_*$ with
respect to the real and imaginary parts of $\xi$. The set of these
gradients is compact and convex, because the gradient depends
affinely on $n$. If the gradient set excluded zero, strict separation
would give a direction of decrease in the real free variables, with
strictly negative directional derivative for all active $n$. By
continuity and compactness, the derivatives remain uniformly
negative in a neighborhood of the active set and for sufficiently
small steps. On the complement of this
neighborhood in the ball, $q_n(Z_*)$ lies uniformly below the
maximum at $Z_*$. For a sufficiently small step, continuity
preserves that strict gap there. Such a step would lower the
maximum, contradicting the choice of $Z_*$.

Hence there is an active $n_*$ for which the gradient of $q_{n_*}$
at $Z_*$ is zero. Convexity of the quadratic $q_{n_*}$ implies that
$Z_*$ minimizes it over the free variables. Therefore
$g_r(n_*)=q_{n_*}(Z_*)=\Cn^{(2)}(W)/w_\perp$. Every $g_r(n)$ is a
lower bound on this normalized value, so $n_*$ attains the dual
maximum and establishes the minimax equality. Concavity follows
because $g_r$ is the pointwise infimum of affine functions of $n$.
\end{proof}

The next two subsections use this optimization to evaluate the bound.
Appendix~\ref{subsec:real-qubit-measurement-proof} uses the resulting
minimizing pairs to construct measurements.

\subsection{The Nagaoka bound for arbitrary weights}

\subsubsection{Proof outline}
In \eqref{eq:real-qubit-dual-max} we maximize the quadratic minimum
$g_r(n)$ over the unit ball. The positive pole $n_+=(0,0,1)$ gives
$w_\perp g_r(n_+)=B_r(W)$. We first test whether a minimizer at $n_+$
retains this cost when the full commutator norm is restored.

If \eqref{eq:closed-condition} fails, neither pole maximizes $g_r$.
Any other boundary maximizer has a partner $(-u,-v,w)$ of
equal value. Concavity makes their midpoint an interior maximizer.
At any interior maximizer, $\nabla g_r=0$ gives both the polynomial
conditions \eqref{eq:weighted-polynomial-system} and the vanishing
of the weighted commutator.

\subsubsection{A lower bound and its equality condition}
\label{subsec:real-qubit-closed-proof}

We first evaluate $g_r$ at $n_+=(0,0,1)$ and compare it with the
value at $n_-=(0,0,-1)$. We then determine when $B_r(W)$ equals
the Nagaoka bound by comparing $q_{n_+}$ with the full objective
at a minimizer of $q_{n_+}$.

\begin{lemma}[Evaluation at the two poles]
\label{lem:pole}
For $n_\pm=(0,0,\pm1)$,
\[
 w_\perp g_r(n_+)=B_r(W),\qquad
 w_\perp g_r(n_-)=B_r(W)-s_r\sqrt{\det W}.
\]
There exists a minimizer $Z$ of $q_{n_+}$ such that
$q_{n_+}(Z)=\max_{\|n\|_2\le1}q_n(Z)$ if and only if
\eqref{eq:closed-condition} holds.
\end{lemma}
\begin{proof}
The vectors $e_1,s$ are eigenvectors of $I+U(n_+)$ with eigenvalue $1$.
On the span of $e_2,e_3$, the only nonzero eigenvalue is $2$, with unit
eigenvector $(e_2-i e_3)/\sqrt2$. Thus
\[
 q_{n_+}(Z)=\|R^{-1/2}Z e_1\|_2^2+\|R^{-1/2}Zs\|_2^2
               +\|R^{-1/2}Z(e_2-i e_3)\|_2^2.
\]
Put $a_0=1-2m=(1+r^2)/2$, $\alpha=a_0/(2m^2)$,
$\beta=-r/(2m^2)$, and $\gamma=1/m$. These are the coefficients in
\[
 R^{-1}=\begin{pmatrix}\alpha&0&\beta&0\\0&\gamma&0&0\\
 \beta&0&\alpha&0\\0&0&0&\gamma\end{pmatrix}.
\]
Only the combination $Z(e_2-i e_3)$ of the $e_2,e_3$ columns enters the
cost. To separate its entries from the remaining freedom, write
$a=Z_{11}$, $b=Z_{32}-iZ_{33}$, $e=Z_{22}-iZ_{23}$ and
$\zeta=Z_{23}$. Conversely, $Z_{22}=e+i\zeta$, $Z_{33}=ib-i\zeta$,
and the trace condition gives $Z_{ss}=-a-e-ib$. These relations
give the three vectors that enter $q_{n_+}$:
\[
 Z e_1=(a,x,y,0)^{\mathsf T},\qquad
 Z(e_2-i e_3)=(x-iy,e,b,0)^{\mathsf T},\qquad
 Z s=(0,0,0,-a-e-ib)^{\mathsf T}.
\]
None of these columns depends on $\zeta$, so the quadratic minimization
leaves $\zeta$ free. Its value will be chosen in the equality test below.
The part of the objective involving $e$ is
$\gamma(|e|^2+|a+e+ib|^2)$, whose unique minimum occurs at
$e=-(a+ib)/2$. The remaining quadratic in $a,b$ has matrix
\[
 Q=\begin{pmatrix}\alpha+\gamma/2&i\gamma/2\\
                    -i\gamma/2&\alpha+\gamma/2\end{pmatrix}
\]
and linear term $2\beta\operatorname{Re}(\bar a y+\bar b(x-iy))$.
Its constant term is
$\alpha(|y|^2+|x-iy|^2)+\gamma |x|^2$.
Solving $Q(a,b)^{\mathsf T}=-\beta (y,x-iy)^{\mathsf T}$ therefore gives
all the minimizers in the form
\begin{equation}
 Z=\begin{pmatrix}a&x&y&0\\x&e+i\zeta&\zeta&0\\
 y&\zeta&ib-i\zeta&0\\0&0&0&e\end{pmatrix},\qquad
 \begin{aligned}
 a&=ry-irmx/a_0,\\
 b&=r(1-m)x/a_0-iry,\\
 e&=-ry-irx/2,
 \end{aligned}
 \label{eq:pole-minimizers}
\end{equation}
where $\zeta\in\mathbb C$ is free. Writing $v_0=(y,x-iy)^{\mathsf T}$,
subtract the quadratic correction $\beta^2 v_0^\dagger Q^{-1}v_0$
from the constant term to obtain
\[
 g_r(n_+)=\frac{2+r^2}{m(1+r^2)}x^2+
          \frac{2}{m}|y|^2+\frac{2}{m}x\operatorname{Im}y
        =\frac{B_r(W)}{w_\perp}.
\]
Since $R$ is real and $U(n_-)=\overline{U(n_+)}$, the real
quadratic costs satisfy $q_{n_-}(Z)=q_{n_+}(\bar Z)$. Conjugation
maps the matrices with responses $(x,y)$ bijectively to those
with responses $(x,\bar y)$, as $x=h/2$ is real. We can therefore
use the calculation at $n_+$ with $\bar y$ in place of $y$.
Only the term containing $\operatorname{Im}y$ changes sign,
giving the stated value at $n_-$.

The normalized Nagaoka objective at $Z$ exceeds $q_{n_+}(Z)$ by
$2(\|\mathbf k\|_2-K_{23})$. This difference vanishes precisely when
$K_{12}=K_{13}=0$ and $K_{23}\ge0$. We now impose these conditions
on the minimizing family \eqref{eq:pole-minimizers}.
With $\zeta=\zeta_1+i\zeta_2$
and $\kappa=\ell_r-\delta$, using
$K=(\operatorname{Re}Z)R^{-1}(\operatorname{Im}Z)-
(\operatorname{Im}Z)R^{-1}(\operatorname{Re}Z)$ in
\eqref{eq:pole-minimizers} gives
\begin{equation}
\label{eq:real-qubit-pole-commutator}
\begin{aligned}
 K_{12}&=\kappa\zeta_1+\chi\zeta_2,\\
 K_{13}&=-\chi\zeta_1+\kappa\zeta_2+\frac{\chi hr}{1+r^2},\\
 K_{23}&=\frac h2(\delta-t_r)+\frac{8}{(1-r^2)^2}
                (hr\zeta_1-\zeta_1^2-\zeta_2^2).
\end{aligned}
\end{equation}
If $\Delta_0=\kappa^2+\chi^2>0$, setting the first two entries to zero determines
\[
 (\zeta_1,\zeta_2)=\frac{hr}{(1+r^2)\Delta_0}(\chi^2,-\chi\kappa).
\]
The last component then is $\tfrac h2(\delta-t_r+b_r\chi^2/\Delta_0)$,
which is nonnegative exactly under \eqref{eq:closed-condition}.
If $\Delta_0=0$, both linear equations are automatic and
$(\zeta_1,\zeta_2)=(hr/2,0)$ gives
$K_{23}=(1-r^2)/(4(1+r^2))>0$. Both sides of
\eqref{eq:closed-condition} vanish. With $K_{12}=K_{13}=0$,
the pole reaches the full objective whenever $K_{23}\ge0$.
To obtain commuting moments, Lemma~\ref{lem:real-qubit-boundary-commuting}
uses a different choice of $\zeta$ for which $K_{23}=0$.

\end{proof}

\subsubsection{Interior directions and commuting minimizers}
\label{subsec:real-qubit-interior}

We evaluate the quadratic minimum at fixed $n$, compute its reflection
symmetry on the sphere, and identify the first moments at an interior
stationary point.

Use the free coordinates $\xi$ from \eqref{eq:free-coordinates}
and write $z=(x,y)^{\mathsf T}$ for the two fixed responses. In
$Z=\sum_{j=1}^4\xi_jF_j+xF_5+yF_6$, where $\xi_j$ is the $j$th
component of $\xi$, the six coefficient matrices are
\[
 (F_1,\ldots,F_6)=(E_{11}-E_{ss},E_{22}-E_{ss},E_{33}-E_{ss},E_{23},E_{12},E_{13}).
\]
With $L=2m^2R^{-1}$, define $M_{ij}(n)=\Tr[(I+U(n))F_i^\dagger L F_j]$.
This writes the quadratic objective as
\[
 2m^2q_n(Z)=
 \begin{pmatrix}\xi\\z\end{pmatrix}^{\!\dagger}
 M(n)\begin{pmatrix}\xi\\z\end{pmatrix},\qquad
 M(n)=\begin{pmatrix}H(n)&T(n)\\T(n)^\dagger&S(n)\end{pmatrix},
 \qquad H(n)\in\mathbb C^{4\times4}.
\]
The block $H(n)$ acts on the free coordinates and $S(n)$ acts
on the responses. In the open ball $I+U(n)\succ0$. Since $R^{-1}\succ0$,
the expression for $q_n$ as a squared norm is positive on every nonzero
matrix. In particular, the linear independence of $F_1,\ldots,F_4$
makes $H(n)\succ0$. Wherever $H(n)\succ0$ on the closed ball,
completing the square in $\xi$ gives
\begin{equation}
 \xi(n)=-H(n)^{-1}T(n)z,\qquad
 2m^2 g_r(n)=z^\dagger S_0(n)z,\qquad
 S_0(n)=S(n)-T(n)^\dagger H(n)^{-1}T(n).
 \label{eq:dual-interior}
\end{equation}
The entries of $M(n)$ are affine in $n$. To write the reduced cost as
a ratio of polynomials, set $D(n)=\det H(n)$ and let $C_{ij}(n)$ be
the determinant of the submatrix of $M(n)$ with rows
$(1,2,3,4,4+i)$ and columns $(1,2,3,4,4+j)$, for $i,j\in\{1,2\}$.
The determinant formula for these bordered matrices gives
\begin{equation}
 C(n)=D(n) S_0(n),\qquad N(n)=z^\dagger C(n)z,
 \qquad g_r(n)=\frac{N(n)}{2m^2D(n)}\quad\text{if }H(n)\succ0.
 \label{eq:det-polynomials}
\end{equation}
Both $D$ and $N$ are real polynomials in real $n$, since $H$ and $C$
are Hermitian there. The polynomials used in
Theorem~\ref{thm:weighted-nagaoka} are $D$ and $N$.

Only in the following calculation on the unit sphere do we allow
the responses $x,y$ to vary. Setting both to zero tests positive
definiteness of $H(n)$. The response vectors for which the quadratic
minimum vanishes then determine $S_0(n)$ up to a scalar factor.
We compute the factor as well to check that reflection preserves it.

\begin{lemma}[Reduced quadratic form on the sphere]
\label{lem:real-qubit-sphere}
If $\|n\|_2=1$ and $|w|<1$ for $n=(u,v,w)$, then $H(n)\succ0$ and
\begin{equation}
 S_0(n)=\frac{(1-r^2)(r^2+3)}{2(2+r^2(1-v^2))}
 \begin{pmatrix}1-u^2&-uv-iw\\-uv+iw&1-v^2\end{pmatrix}.
 \label{eq:sphere-schur}
\end{equation}
In particular, $g_r(u,v,w)=g_r(-u,-v,w)$ on the sphere away from the two poles.
\end{lemma}
\begin{proof}
In \eqref{eq:free-coordinates} let $z=(x,y)^{\mathsf T}$ range over
$\mathbb C^2$, retaining the block structure, symmetry and zero trace of $Z$.

Let $v_+$ be a unit triplet eigenvector of $U(n)$ with eigenvalue
$+1$, extended by zero on the singlet. Since $U(n)$ is purely
imaginary, $\overline{v_+}$ has eigenvalue $-1$ and spans the
kernel of $I+U(n)$. The expression for $q_n$ as a squared norm shows
that $q_n(Z)=0$ precisely when $Z$ annihilates the orthogonal
complement of $\overline{v_+}$. Such a matrix has the form
$Z=bv_+^{\mathsf T}$ for some column $b$. The condition
$Z^{\mathsf T}=Z$ forces $b$ to be proportional to $v_+$.
Conversely, every multiple of $v_+v_+^{\mathsf T}$ has this block
structure and annihilates that complement. Its trace is zero
because $v_+$ and $\overline{v_+}$ are orthogonal.

The projector onto $v_+$ is $(U^2+U)/2$ on the triplet. Its $(1,1)$ entry
is $(1-w^2)/2$, so $(v_+)_1\ne0$. The vector
$d=((v_+)_2,(v_+)_3)^{\mathsf T}$ is nonzero since its squared norm is
$(1+w^2)/2$. The matrix $Z=\lambda v_+v_+^{\mathsf T}$ has
response vector $(Z_{12},Z_{13})^{\mathsf T}=\lambda(v_+)_1 d$.
Thus the only matrix with $q_n(Z)=0$ and both responses zero is
$Z=0$. The restriction to the free coordinates is therefore
positive definite, so $H(n)\succ0$. For any prescribed response
vector, \eqref{eq:dual-interior} gives the attained minimum over
$\xi$. This minimum vanishes exactly for the responses in
$\operatorname{span}(d)$. Hence $S_0(n)\succeq0$ has that line as
its kernel and is a positive multiple of
$2(\|d\|_2^2 I_2-dd^\dagger)$.

The $e_2,e_3$ principal submatrix of $(U^2+U)/2$ is
\[
 dd^\dagger=\tfrac12
 \begin{pmatrix}1-v^2&uv+iw\\uv-iw&1-u^2\end{pmatrix}.
\]
Subtracting this block from $\|d\|_2^2 I_2$ and multiplying by two
gives the matrix factor in \eqref{eq:sphere-schur}.

\Needspace{11\baselineskip}
To determine the multiplier, we compute the $(1,1)$ entry of $S_0$
from $C_{11}/D$. Put $d_s=(1-r^2)^2(1-w^2)/4$.
Let $a_0=(1+r^2)/2$ and $b_0=(1-r^2)/2$. The diagonal of $M$ is
$(1,2b_0,1,1,1,2a_0)$ and the entries above the diagonal are
\[
 \begin{array}{c|lllll}
  i\backslash j&2&3&4&5&6\\\hline
  1&b_0&b_0+irv&iru&-ia_0u&-r-ia_0v\\
  2&&b_0&-ib_0w&ib_0u&0\\
  3&&&ia_0w&-irw&-r+ia_0v\\
  4&&&&-r+ib_0v&i(a_0u+rw)\\
  5&&&&&-i(a_0w+ru)
 \end{array}
\]
The entries below the diagonal are their conjugates. The determinants
$D$ and $C_{11}$ use the leading $4\times4$ and $5\times5$ blocks,
respectively. In each, use $M_{22}=2b_0>0$ to clear the
off-diagonal entries in column $2$ by row operations. The result
is $2b_0$ times the determinant of the block with entries
$M_{ij}-M_{i2}M_{2j}/(2b_0)$ for $i,j\ne2$.
Writing $\sigma=u^2+v^2+w^2-1$, expansion of these smaller
determinants gives
\[
 \begin{aligned}
 D
 &=d_s\bigl(2+r^2(1-v^2)\bigr)
   -\frac{r^2(1-r^2)(r^2+3)}4\,\sigma,\\
 C_{11}
 &=d_s\frac{(1-r^2)(r^2+3)}{2}(1-u^2)
   -\frac{(1-r^2)^2}{8}\,\sigma
    \bigl(1+4r^2+r^4+2r^4v^2+4ruw-2r^2\sigma\bigr).
 \end{aligned}
\]
On the sphere, $\sigma=0$ in both identities.
Comparing $C_{11}/D$ to $1-u^2$ gives the coefficient in
\eqref{eq:sphere-schur} when $1-u^2>0$. The formula extends to the
remaining points with $|w|<1$ by continuity, because $H$ is positive
definite there. On the sphere away from the poles, the scalar factor
and the $2\times2$ matrix in \eqref{eq:sphere-schur} are both invariant
under $(u,v,w)\mapsto(-u,-v,w)$. Evaluating the form at the fixed
responses from \eqref{eq:response-entries} in
\eqref{eq:dual-interior} gives the claimed symmetry of $g_r$.
\end{proof}

\begin{lemma}[First moments at an interior maximizer]
\label{lem:interior}
At any maximizer of $g_r$ in the open ball, the unique minimizer of $q_n$
gives a commuting pair of moments minimizing the Nagaoka objective.
\end{lemma}
\begin{proof}
At an interior direction, \eqref{eq:dual-interior} gives the unique
quadratic minimizer $Z(n)$. In real coordinates for $\xi$, the chain
rule gives
\[
 \partial_{n_j}g_r(n)=\partial_{n_j}q_n(Z(n))
    +\nabla_\xi q_n(Z(n))\cdot\partial_{n_j}\xi(n)
    =2\mathbf k_j(Z(n)).
\]
The second term vanishes by quadratic optimality. At an interior
maximizer the gradient is zero, so $K=0$. Recover the moments from
\begin{equation}
 A=R^{-1/2}(\operatorname{Re}Z)R^{-1/2},\qquad
 B=R^{-1/2}(\operatorname{Im}Z)R^{-1/2},\qquad
 X_2=B/\delta,\qquad X_1=A-\chi X_2.
 \label{eq:real-qubit-recover-moments}
\end{equation}
Since $R\succ0$ and $[A,B]=\delta[X_1,X_2]$, the pair $X_1,X_2$
commutes. The normalized Nagaoka objective at this pair equals
$q_n(Z(n))$, which is the optimal value by Lemma~\ref{lem:ball}.
\end{proof}

\subsubsection{Proof of Theorem~\texorpdfstring{\ref{thm:weighted-nagaoka}}{5.1}}
\label{subsec:proof-weighted-nagaoka}

\begin{proof}
Let $F(Z)=\max_{\|n\|_2\le1}q_n(Z)$ on the affine set in
\eqref{eq:free-coordinates}. The real qubit data have $R\succ0$, and
$W\succ0$ gives $w_\perp>0$ and $\delta>0$. Lemma~\ref{lem:ball} gives
an attained minimum of $F$ equal to $\Cn^{(2)}(W)/w_\perp$, and an
attained maximum of $g_r$ with the same value.

\noindent\emph{The closed-form value.}
At $n_+=(0,0,1)$, Lemma~\ref{lem:pole} gives
$g_r(n_+)=B_r(W)/w_\perp$. Thus $B_r(W)$ is a lower bound. If the
minimum of $F$ equals $g_r(n_+)$, then a minimizing $Z_*$ satisfies
\[
 g_r(n_+)\le q_{n_+}(Z_*)\le F(Z_*)=g_r(n_+).
\]
Hence $Z_*$ minimizes $q_{n_+}$ and saturates the support inequality
$q_{n_+}(Z_*)\le F(Z_*)$. Conversely, a minimizer of $q_{n_+}$ that
saturates that inequality has $F(Z)=g_r(n_+)$. Lemma~\ref{lem:pole}
states that such a minimizer exists precisely under
\eqref{eq:closed-condition}, including $\Delta_0=0$. It follows that
$\Cn^{(2)}(W)=B_r(W)$ exactly when the test holds.

\noindent\emph{The value when the test fails.}
We then have $\Cn^{(2)}(W)>B_r(W)$, so $n_+$ cannot maximize $g_r$.
Lemma~\ref{lem:pole} gives $g_r(n_-)<g_r(n_+)$ since
$s_r\sqrt{\det W}>0$, excluding $n_-$. If a maximizer $n=(u,v,w)$
lies on the sphere, it therefore satisfies $|w|<1$. The hypotheses of
Lemma~\ref{lem:real-qubit-sphere} hold, so $(-u,-v,w)$ is also a
maximizer. By the concavity in Lemma~\ref{lem:ball}, their midpoint
$(0,0,w)$ maximizes $g_r$, and it lies in the open ball. Thus an
interior maximizer exists whether the initial maximizer is on the
sphere or in the interior.

In the open ball, $D(n)>0$ and \eqref{eq:det-polynomials} gives
$P(n,t)=2m^2D(n)(g_r(n)-t)$. Thus $P(n,t)=0$ is equivalent to
$t=g_r(n)$. Holding $t$ fixed at a point with $P(n,t)=0$ gives
$\nabla_nP=2m^2D(n)\nabla g_r(n)$. An interior maximizer therefore
solves \eqref{eq:weighted-polynomial-system} with $t=g_r(n)$.
Conversely, every solution is an interior stationary point of the
concave $g_r$ and hence maximizes it on the closed ball. All solutions
give the same value $t=\Cn^{(2)}(W)/w_\perp$. For any such solution,
$n$ meets the hypothesis of Lemma~\ref{lem:interior}, so the first
moments obtained from its quadratic minimizer commute and minimize
the Nagaoka objective.
\end{proof}

\subsection{The one-variable formula for diagonal weights}

\subsubsection{Proof outline}
For $r\le r_*(W)$, Theorem~\ref{thm:weighted-nagaoka} gives $B_r(W)$.
Above this radius we first obtain a commuting minimizer with the
symmetry \eqref{eq:real-qubit-operators}, including when $\delta=\ell_r$.
We return to the triplet--singlet basis of \eqref{eq:real-qubit-local-data},
fix $X_1$ and optimize $X_2$ in its eigenbasis. The response
of $X_1$ fixes the scale of its adjacent entries, leaving the ratio
$k=b/a$. Excluding the endpoints reduces the search to
\eqref{eq:real-qubit-algebraic}.

\subsubsection{A commuting minimizer for diagonal weights}
\label{subsec:real-qubit-commuting-existence}

Assume $c=0$ and write $V=\sigma_z^{\otimes2}$. Conjugation by $V$
preserves $R,T_2$ and changes the sign of $T_1$. Thus the transformation
$(X_1,X_2)\mapsto(-VX_1V,VX_2V)$ preserves the trace constraints and the Nagaoka
objective for diagonal $W$. Its fixed pairs are odd in $X_1$ and even
in $X_2$ under conjugation by $V$. Since $V$ is
$\operatorname{diag}(1,-1,1,-1)$ in the ordered triplet--singlet basis
of Eq.~\eqref{eq:real-qubit-local-data}, the real block-diagonal fixed
pairs have the form
\begin{equation}
 X_1=\begin{pmatrix}0&a&0&0\\a&0&b&0\\0&b&0&0\\0&0&0&0\end{pmatrix},\qquad
 X_2=\begin{pmatrix}d_1&0&d_{13}&0\\0&d_2&0&0\\
 d_{13}&0&d_3&0\\0&0&0&d_4\end{pmatrix},
 \label{eq:real-qubit-operators}
\end{equation}
with real entries. In particular the transverse response requires
$\sqrt2(pa+qb)=1$.

\begin{lemma}[A commuting fixed pair above the critical radius]
\label{lem:real-qubit-commuting}
For diagonal $W$ and $r>r_*(W)$, the Nagaoka objective has a commuting
minimizer of the form \eqref{eq:real-qubit-operators}. If also
$\delta=\ell_r$, both commuting and noncommuting pairs of that form
attain $B_r(W)$.
\end{lemma}
\begin{proof}
First suppose $\delta\ne\ell_r$. Since $r>r_*(W)$ we have
$\delta<t_r$, so Eq.~\eqref{eq:closed-condition} fails.
The proof of Theorem~\ref{thm:weighted-nagaoka} gives a maximizing
direction in the open ball.
Consider real symmetric block-diagonal pairs satisfying the trace
constraints of Appendix~\ref{subsec:real-qubit-reduction}. Every Nagaoka
minimizer in this class also minimizes $q_n$ for the interior
maximizer $n$: its $q_n$ value is bounded below by $g_r(n)$ and
above by the normalized Nagaoka minimum, which equals $g_r(n)$.
Since $q_n$ is strictly convex in the free variables, the Nagaoka
minimizer in this class is unique. The map
$(X_1,X_2)\mapsto(-VX_1V,VX_2V)$ preserves the class and its
objective, so it fixes this unique pair. The pair thus has the
form \eqref{eq:real-qubit-operators}, and it commutes by
Lemma~\ref{lem:interior}.

Now suppose $\delta=\ell_r$. The minimum at $n_+$ is attained by the
family in Eq.~\eqref{eq:pole-minimizers}. With $\chi=0$ and $\zeta$
real, the entries $Z_{12},Z_{23}$ are real and the diagonal entries
and $Z_{13}$ are purely imaginary. In the rotated basis $(e_1,e_2,e_3,s)$,
$V$ is still $\operatorname{diag}(1,-1,1,-1)$. Thus $VZV=-\bar Z$.
Since $V$ commutes with $R$ and $Z=\sqrt R(X_1+i\delta X_2)\sqrt R$,
this gives the required odd and even symmetries. The first two
components of the commutator in Eq.~\eqref{eq:real-qubit-pole-commutator}
vanish. Its third component is a quadratic in real $\zeta$ with
negative leading coefficient and maximum $(1-r^2)/(4(1+r^2))>0$
at $\zeta=hr/2$. Hence it has two real roots, and $K_{23}$ is
nonnegative at both roots and at the vertex. With
$K_{12}=K_{13}=0$, all three choices satisfy
$2(\|\mathbf k\|_2-K_{23})=0$. This is the difference between
the normalized Nagaoka objective and $q_{n_+}(Z)$, as shown in
the proof of Lemma~\ref{lem:pole}. Every member of
\eqref{eq:pole-minimizers} minimizes $q_{n_+}$, with value
$B_r(W)/w_\perp$, so these choices attain $B_r(W)$ for the
full objective. The pairs at the roots commute because $K=0$.
The pair at the vertex is noncommuting because $K_{23}>0$.
\end{proof}

\subsubsection{Scalar minimization on the symmetric commuting class}
\label{subsec:real-qubit-commuting-evaluation}

\begin{lemma}[Minimum over symmetric commuting pairs]
\label{lem:diagonal-scalar-minimum}
Let $W\succ0$ be diagonal and $r>r_*(W)$. Restrict the weighted Nagaoka
objective to commuting pairs satisfying the trace constraints and having the form
\eqref{eq:real-qubit-operators}. Its minimum on this class is
\[
 \min_{\substack{k>0\\P_{r,W}(k)=0}} f_{r,W}(k),
\]
where $f_{r,W}$ and $P_{r,W}$ are defined in
Section~\ref{subsec:real-qubit-diagonal}. The polynomial is nonzero,
has degree at most nine, and has a finite nonempty set of positive
real roots.
\end{lemma}
\begin{proof}
We minimize the radial cost at fixed $X_1$, then minimize the total
cost over $X_1$ within the stated class.

\smallskip
\noindent\textit{Minimization over the radial first moment.}
For fixed $a,b$, not both zero by the tangent constraint, let $Q$
be the orthogonal projection onto the span of $(b,0,-a)^{\mathsf T}$
in the triplet. Let $P_t,P_s$ denote the triplet and singlet
projections. The triplet restriction of $X_1$ has the three distinct
eigenvalues $0,\pm\sqrt{a^2+b^2}$ and kernel projection $Q$.
On the triplet, a commuting $X_2$ is diagonal in this eigenbasis.
The singlet provides a second zero eigenvector of $X_1$ and remains
a separate block by \eqref{eq:real-qubit-operators}.
Conjugation by $\sigma_z^{\otimes2}$ changes the sign of $X_1$
and preserves $X_2$ in Eq.~\eqref{eq:real-qubit-operators}.
It therefore interchanges the positive and negative eigenspaces
of $X_1$ and forces equal $X_2$ eigenvalues there. Thus all commuting $X_2$ in the reduced family
have the form
\[
 X_2=z_A(P_t-Q)+z_BQ+z_sP_s.
\]
For the radial response, the two nonzero eigenspaces of $X_1$ can
be grouped because they carry the same eigenvalue $z_A$ of $X_2$.
Index the three resulting projections $(Q_A,Q_B,Q_s)$ as
$(P_t-Q,Q,P_s)$ and set $w_j=\Tr(RQ_j)$ and $d_j=\Tr(T_2Q_j)$.
Direct evaluation gives
\[
\begin{array}{c|cc}
 Q_j&w_j&d_j\\\hline
 P_t-Q&\dfrac{pa^2+qb^2}{a^2+b^2}&\dfrac{a^2-b^2}{2(a^2+b^2)}\\[4pt]
 Q&\dfrac{p^2b^2+q^2a^2}{a^2+b^2}&\dfrac{pb^2-qa^2}{a^2+b^2}\\[4pt]
 P_s&m&-r/2
\end{array}
\]
All $w_j>0$, $\sum_jw_j=1$, and $\sum_jd_j=0$. Since $VT_1V=-T_1$
and $VX_2V=X_2$, conjugation by $V$ gives
$\Tr(T_1X_2)=\Tr[(VT_1V)(VX_2V)]=-\Tr(T_1X_2)$, so this response
vanishes. The remaining constraints on $X_2$ are the centering
condition $\sum_jw_jz_j=0$
and the radial response condition $\sum_jd_jz_j=1$.
Write $I_{\mathrm{rad}}(a,b)=\sum_jd_j^2/w_j$, which is positive
because $d_s=-r/2$ for the singlet and $r>r_*(W)>0$.
Cauchy--Schwarz gives
$\sum_jw_jz_j^2\ge 1/I_{\mathrm{rad}}(a,b)$, with equality at
$z_j=d_j/[w_j I_{\mathrm{rad}}(a,b)]$. This choice also satisfies
centering and the radial response condition. The optimized cost
at fixed $a,b$ is $w_\perp(pa^2+qb^2)+w_\parallel/I_{\mathrm{rad}}(a,b)$.

\smallskip
\noindent\textit{Minimization over the ratio of transverse entries.}
For all $a,b$ in \eqref{eq:real-qubit-operators}, $VX_1V=-X_1$
and $V$ preserves $R,T_2$. Hence $\Tr(RX_1)=\Tr(T_2X_1)=0$.
We replace $a,b$ by $|a|,|b|$ and rescale to preserve the remaining
condition $\sqrt2(pa+qb)=1$. This multiplies both magnitudes by
$(pa+qb)/(p|a|+q|b|)\le1$. Thus the transverse cost cannot increase,
and the ratios of the squares, which determine $I_{\mathrm{rad}}(a,b)$,
are unchanged. We may therefore use $k=b/a\ge0$, including the
endpoint $k=\infty$ when $a=0$. For finite $k$,
$a=[\sqrt2(p+qk)]^{-1}$ and $b=ka$. Substitution into the table
gives $I_{\mathrm{rad}}(a,b)=G_r(k)$ and total cost
$f_{r,W}(k)$ defined in Section~\ref{subsec:real-qubit-diagonal}.

The endpoints cannot minimize this function. The contribution
$1/G_r(k)$ is an even rational function of $k$, regular at zero;
the derivative of the first term at zero is $-w_\perp q/p^2<0$. In
the coordinate $\ell=1/k$ at the other endpoint, the analogous
one-sided derivative at zero is $-w_\perp p/q^2<0$, since the second term
is again regular and even there. The cost extends continuously to
the compactified interval $[0,\infty]$, so its minimum is attained
at a finite positive $k$.

Putting the three terms of $G_r$ over $(1+k^2)D_r(k)$
gives the numerator
\begin{align*}
 &4m(p+qk^2)(pk^2-q)^2+m(q^2+p^2k^2)(1-k^2)^2\\
 &\qquad{}+r^2(1+k^2)(p+qk^2)(q^2+p^2k^2).
\end{align*}
Using $p=(1+r)/2$ and $q=(1-r)/2$, this polynomial factors as
$(1+k^2)A_r(k)$, where
\[
 16A_r(k)=(3-r)(1-r)^2(1+r)
 +2(r^4+10r^2-3)k^2+(1-r)(1+r)^2(r+3)k^4.
\]
Thus $G_r=A_r/D_r$, with the quartic $A_r$ used in the definition
of $P_{r,W}$. Differentiation now gives
\[
 f_{r,W}'(k)=\frac{w_\perp m(k-1)}{(p+qk)^3}
       +w_\parallel\frac{D_r'(k)A_r(k)-D_r(k)A_r'(k)}{A_r(k)^2}.
\]
Here $A_r,D_r>0$ on $[0,\infty)$, so clearing the denominators
introduces no spurious positive roots. The numerator is $P_{r,W}(k)$.
It has degree at most nine: both $A_r,D_r$ are even polynomials
of degree at most four, and the terms of degree seven in
$D_r'A_r-D_rA_r'$ cancel, leaving degree at most five in this
odd difference. The second term of $P_{r,W}$ thus has degree at
most eight, and its first term has degree at most nine.
The polynomial is nonzero since $f_{r,W}'(0)<0$.
Every minimizing $k$ is a positive root
of $P_{r,W}$, and that root set is nonempty by the interior minimum
argument. Evaluating $f_{r,W}$ on this finite root set therefore gives
its minimum over $k>0$.
\end{proof}

\subsubsection{Proof of Theorem~\texorpdfstring{\ref{thm:real-qubit-diagonal}}{5.2}}
\label{subsec:proof-diagonal-nagaoka}

\begin{proof}
For diagonal $W$, we have $\chi=0$ and $\delta=\sqrt{w_\parallel/w_\perp}$. If
$r\le r_*(W)$, the definition \eqref{eq:real-qubit-threshold} gives
$\delta\ge t_r$. Substituting these conditions into
\eqref{eq:closed-condition} verifies the test, so
Theorem~\ref{thm:weighted-nagaoka} gives $\Cn^{(2)}(W)=B_r(W)$.

Now let $r>r_*(W)$. This range and diagonality of $W$ give exactly
the hypotheses of Lemma~\ref{lem:real-qubit-commuting}. It supplies a
commuting Nagaoka minimizer of the form \eqref{eq:real-qubit-operators},
also at the exceptional value $\delta=\ell_r$. Therefore the minimum
over commuting pairs of that form satisfying the trace constraints equals the unrestricted
Nagaoka minimum. With the same diagonal weight and the same radius,
Lemma~\ref{lem:diagonal-scalar-minimum} applies to this restricted
class. Its minimum formula gives \eqref{eq:real-qubit-algebraic}, and
its conclusions on $P_{r,W}$ give the degree bound, nonzero polynomial,
and finite nonempty set of positive roots. The pair supplied by
Lemma~\ref{lem:real-qubit-commuting} also proves the claimed existence
of a commuting first-moment minimizer.
\end{proof}

\subsection{Optimal measurements}

\subsubsection{Proof outline}
When \eqref{eq:closed-condition} fails, Theorem~\ref{thm:weighted-nagaoka}
gives commuting minimizing moments. When the two sides of
\eqref{eq:closed-condition} are equal, we obtain such a pair
at $n_+$ in Appendix~\ref{subsec:real-qubit-boundary-commuting}.
Measuring a joint eigenbasis gives at most four outcomes in both cases.

When \eqref{eq:closed-condition} holds strictly,
Lemma~\ref{lem:real-triplet-realization} realizes the minimizing triplet
moments with at most four outcomes and pays exactly the commutator
term in added cost. The singlet contributes one more outcome.
For the lower bounds, we keep the original labels when decomposing the
effects and use equality at $n_+$ to restrict the support of each label.

\subsubsection{Commuting minimizers at equality in the closed-form test}
\label{subsec:real-qubit-boundary-commuting}

\begin{lemma}[A commuting minimizer at equality in the closed-form test]
\label{lem:real-qubit-boundary-commuting}
If \eqref{eq:closed-condition} holds with equality, there is a
real block-diagonal commuting pair of first moments that minimizes
the Nagaoka objective.
\end{lemma}
\begin{proof}
Use the minimizing family \eqref{eq:pole-minimizers} at $n_+$. If
$\Delta_0>0$, set $K_{12}=K_{13}=0$ by the solution of the two linear
equations in \eqref{eq:real-qubit-pole-commutator}. For this solution
$K_{23}=\tfrac h2(\delta-t_r+b_r\chi^2/\Delta_0)=0$ by equality in
\eqref{eq:closed-condition}.

If $\Delta_0=0$, the first two entries of the commutator vanish for
every $\zeta$. For real $\zeta$, the last entry in
\eqref{eq:real-qubit-pole-commutator} is a quadratic with negative
leading coefficient and positive value at $\zeta=hr/2$. It therefore
has a real root. Choose $\zeta$ to be this root so that $K_{23}=0$.

In either case $K=0$. The moments are real and block diagonal by
construction, and they commute because $R\succ0$ and $\delta>0$ in
$K=\delta\sqrt R[X_1,X_2]\sqrt R$. The support inequality is saturated
at $n_+$ since all three components of $K$ vanish. The normalized
objective therefore equals the minimum $g_r(n_+)$ of $q_{n_+}$ and
attains the dual lower bound from Lemma~\ref{lem:ball}.
\end{proof}

\Needspace{10\baselineskip}
\subsubsection{Realization of a pair of moments on the triplet}
\label{subsec:real-triplet-realization}

Theorem~4.2 of Ref.~\cite{KSW2009} characterizes when two real
symmetric matrices admit a commuting symmetric completion in one
additional dimension. Here we also require the added quadratic cost
to equal the commutator term in Eq.~\eqref{eq:triplet-dilation-cost}.

\begin{lemma}[Realization on a three-dimensional block]
\label{lem:real-triplet-realization}
Let $A_+,B_+$ be real symmetric matrices on a three-dimensional block,
let $R_+$ be real symmetric positive definite, and set
$L=R_+^{1/2}[A_+,B_+]R_+^{1/2}$. If $L\ne0$, a POVM
$\{M_j\}_{j=1}^4$ and real pairs $(a_j,b_j)$ can be chosen so that
\[
 \sum_j a_j M_j=A_+,\qquad \sum_j b_j M_j=B_+,
 \qquad
 \sum_j (a_j^2+b_j^2)\Tr(R_+M_j)
 =\Tr[R_+(A_+^2+B_+^2)]+\|iL\|_1.
\]
\end{lemma}
\begin{proof}
We add one dimension to the block and seek commuting real
symmetric matrices of the form
\[
 \widetilde A=\begin{pmatrix}A_+&x\\x^{\mathsf T}&\alpha\end{pmatrix},
 \qquad
 \widetilde B=\begin{pmatrix}B_+&y\\y^{\mathsf T}&\beta\end{pmatrix}.
\]
Their upper left commutator block is
$[A_+,B_+]+xy^{\mathsf T}-yx^{\mathsf T}$ and their upper right block
is $A_+y-B_+x+\beta x-\alpha y$. The scalar lower right block
vanishes since $x^{\mathsf T}y=y^{\mathsf T}x$. We first choose $x,y$
to cancel the upper left block and give the required second-moment
cost.

The commutator $[A_+,B_+]$ is real skew-symmetric. Since $R_+^{1/2}$
is real symmetric, $L$ is also real skew-symmetric. It is nonzero
and of order three, so it has rank two. Choose orthonormal
real vectors $u,v$ and $\nu>0$ such that
$L=\nu(vu^{\mathsf T}-uv^{\mathsf T})$. With
$x=\sqrt\nu R_+^{-1/2}u$ and $y=\sqrt\nu R_+^{-1/2}v$, we have
\begin{align}
 xy^{\mathsf T}-yx^{\mathsf T}&=-[A_+,B_+],\label{eq:triplet-dilation-commutator}\\
 \Tr[R_+(xx^{\mathsf T}+yy^{\mathsf T})]&=2\nu=\|iL\|_1.
 \label{eq:triplet-dilation-cost}
\end{align}
To cancel the upper right block, we rotate $(x,y)$ so that
$A_+y-B_+x$ lies in $\operatorname{span}(x,y)$, where the term
$\beta x-\alpha y$ can cancel it. The rotation
$(x_\phi,y_\phi)=(x\cos\phi+y\sin\phi,-x\sin\phi+y\cos\phi)$
preserves both $xy^{\mathsf T}-yx^{\mathsf T}$ and
$xx^{\mathsf T}+yy^{\mathsf T}$, hence it preserves
\eqref{eq:triplet-dilation-commutator} and \eqref{eq:triplet-dilation-cost}.
Let $z$ be a real unit normal to this plane. The normal component
$z^{\mathsf T}(A_+y_\phi-B_+x_\phi)$ is a linear combination of
$\cos\phi$ and $\sin\phi$, so we choose an angle where it vanishes.
For this rotated pair, still denoted $x,y$, choose real $\alpha,\beta$
satisfying $A_+y-B_+x+\beta x-\alpha y=0$. Both blocks now vanish,
and the lower left block is the negative transpose of the upper right
one. Thus $\widetilde A$ and $\widetilde B$ commute.

Let $Q_j$ be the rank-one projections of a joint eigenbasis and
$(a_j,b_j)$ the corresponding eigenvalue pairs. With $V$ the inclusion
of the original block, put $M_j=V^\dagger Q_j V$. These effects sum to
the original block identity. Compression of the spectral decompositions
of $\widetilde A,\widetilde B$ gives the required first moments.
Compression of their squares gives second moments
$A_+^2+xx^{\mathsf T}$ and $B_+^2+yy^{\mathsf T}$, so
\eqref{eq:triplet-dilation-cost} gives the stated cost.
\end{proof}

\subsubsection{Proof of Theorem~\texorpdfstring{\ref{thm:real-qubit-optimal-measurement}}{5.3}}
\label{subsec:real-qubit-measurement-proof}

\begin{proof}
Since $0\le r<1$, the reference state is positive definite.
For the constructions we use real block-diagonal minimizing pairs
as in Appendix~\ref{subsec:real-qubit-reduction}. The lower bounds
will start from an arbitrary optimal finite strategy.

\noindent\emph{When the test fails or holds with equality.}
If \eqref{eq:closed-condition} fails, Theorem~\ref{thm:weighted-nagaoka}
supplies a commuting minimizing pair. If it holds with equality,
Lemma~\ref{lem:real-qubit-boundary-commuting} applies and supplies such
a pair. Measure a joint eigenbasis on the triplet and the singlet
projection, assigning the two eigenvalues of $X_1,X_2$ as the estimates.
There are at most three triplet outcomes and one singlet outcome.
The first moments are $X_1,X_2$, so the strategy is locally unbiased.
The second moments are $X_1^2,X_2^2$, and the commutator is zero. The
weighted risk therefore equals the minimizing Nagaoka objective.

\noindent\emph{When the test holds with strict inequality.}
By Lemma~\ref{lem:pole}, take a minimizing pair from the positive pole
whose matrix $Z$ satisfies $q_{n_+}(Z)=\max_{\|n\|_2\le1}q_n(Z)$. Strict inequality in
\eqref{eq:closed-condition} implies $\Delta_0>0$, and the calculation
following \eqref{eq:real-qubit-pole-commutator} gives $K_{23}>0$.
The triplet restrictions $A_+,B_+$ of the transformed moments
$A,B$ are real symmetric. By \eqref{eq:real-qubit-local-data}, the
triplet reference block $R_+$ is diagonal with entries $p^2,m,q^2$
in the basis used there, so it is real symmetric positive definite.
The matrix $L=R_+^{1/2}[A_+,B_+]R_+^{1/2}$ is nonzero
since its $(2,3)$ entry in the rotated basis is $K_{23}>0$. Thus
Lemma~\ref{lem:real-triplet-realization} applies.
Its POVM has at most four triplet outcomes, realizes $A_+,B_+$ as its
first moments, and gives normalized triplet cost
$\Tr[R_+(A_+^2+B_+^2)]+\|iL\|_1$. Adjoin the singlet projection
and assign to that outcome the singlet entries of $A,B$. The
resulting measurement has at most five outcomes and realizes
$A,B$ on the whole two-copy space. The singlet contributes only
its quadratic cost, since its commutator vanishes. Also $K$ is
$L$ on the triplet and zero on the singlet, so the total cost
for the transformed estimates is
$\Tr[R(A^2+B^2)]+\|iK\|_1$, the normalized Nagaoka objective at
this minimizing pair.

For each outcome with transformed estimate pair $\mathbf a_j=(a_j,b_j)^{\mathsf T}$,
use $G^{-1}\mathbf a_j$ as the estimate pair. The first moments are then
the prescribed $X_1,X_2$, which gives local unbiasedness. The
weighted quadratic cost at that outcome is
\[
 (G^{-1}\mathbf a_j)^{\mathsf T}W(G^{-1}\mathbf a_j)=w_\perp\|\mathbf a_j\|_2^2,
\]
since $W=w_\perp G^{\mathsf T}G$. Summing over outcomes shows that
the weighted risk is $w_\perp$ times the normalized cost and
equals the Nagaoka bound.

For both constructions the Nagaoka bound is the optimal weighted risk
by Corollary~\ref{cor:two-copy}, applied to the real qubit model
in Section~\ref{subsec:real-qubit-canonical}. The inverse unitary
and parameter transformations from that section return the
strategy to the original model with the same risk and outcome count.

\smallskip
\noindent\emph{Necessity when \eqref{eq:closed-condition} holds.}
Consider any optimal finite strategy. Average each effect under the
swap and entrywise complex conjugation, retaining its estimate.
Since $R,T_1,T_2$ are real and swap invariant, this preserves each
probability and its two derivatives. The averaged effects are real and
block diagonal. Decompose each into real rank-one pieces
$v_jv_j^{\mathsf T}$ supported on the triplet or the singlet.
All pieces of an original outcome retain its label and the same
complex estimate $\tau_j=\hat\eta_1+(\chi+i\delta)\hat\eta_2$.
We count the original labels throughout.

Write $u_j=\sqrt R\,v_j$. Then
$\sum_j u_ju_j^{\mathsf T}=R$ and
$Z=\sum_j\tau_j u_ju_j^{\mathsf T}$ satisfies
\eqref{eq:free-coordinates}. To bound the number of labels, we
exploit equality in the bound at the positive pole separately for each
piece. Using the three vectors $\mathcal D=\{e_1,s,e_2-i e_3\}$ from the
proof of Lemma~\ref{lem:pole}, we obtain
\[
 \frac{\Cn^{(2)}(W)}{w_\perp}-q_{n_+}(Z)
 =\sum_j\sum_{d\in\mathcal D}
 \left|\tau_j u_j^{\mathsf T}d-u_j^{\mathsf T}R^{-1}Zd\right|^2 .
\]
Indeed, $\sum_{d\in\mathcal D}|u_j^{\mathsf T}d|^2=\|u_j\|^2$
since $u_j$ is real, so the first squares sum to the normalized risk.
For each $d$, the second squares sum to $\|R^{-1/2}Zd\|^2$
by $\sum_j u_ju_j^{\mathsf T}=R$. The cross term is
\[
 -2\operatorname{Re}\!\left[
 d^\dagger\Big(\sum_j\bar\tau_j u_ju_j^{\mathsf T}\Big)R^{-1}Zd
 \right]=-2\|R^{-1/2}Zd\|^2,
\]
since the sum in parentheses is $Z^\dagger$.
By Theorem~\ref{thm:weighted-nagaoka} and
Lemma~\ref{lem:pole}, $q_{n_+}(Z)\ge B_r(W)/w_\perp
=\Cn^{(2)}(W)/w_\perp$. Thus $Z$ belongs to \eqref{eq:pole-minimizers}
and every residual vanishes. Transpose each scalar residual
without conjugating it. Since $Z^{\mathsf T}=Z$, setting
$\mathcal Z=ZR^{-1}$ gives
\[
 d^{\mathsf T}(\tau_j I-\mathcal Z)u_j=0 \qquad(d\in\mathcal D).
\]
Multiplying \eqref{eq:pole-minimizers} by $R^{-1}$ yields, independently
of $\zeta$,
\[
 \begin{aligned}
 \mathcal Z_{11}=\mathcal Z_{ss}&=e/m=:\tau_s,& \mathcal Z_{12}&=1/s_r,\\
 \mathcal Z_{13}&=\chi+i(\delta+r^2\ell_r),&
 (e_2-i e_3)^{\mathsf T}\mathcal Z e_1&=\ell_r+\delta-i\chi .
 \end{aligned}
\]
For a nonzero triplet piece, set
$\alpha=u_j=(\alpha_1,\alpha_2,\alpha_3,0)^{\mathsf T}$ and
$\tau=\tau_j$. The equation for $e_1$ reads
\[
 (\tau-\tau_s)\alpha_1=\mathcal Z_{12}\alpha_2+\mathcal Z_{13}\alpha_3.
\]
Since $\mathcal Z_{12}>0$ and $\operatorname{Im}\mathcal Z_{13}>0$, we have $\alpha_1\ne0$
and $\tau$ determines both real ratios $\alpha_2/\alpha_1,\alpha_3/\alpha_1$. Thus all
triplet pieces of one label are collinear, also after applying
$R^{-1/2}$. Each averaged effect has triplet rank at most one.

The equation for $s$ forces every singlet piece to have estimate
$\tau_s$. A triplet piece with this estimate would satisfy $\alpha\propto e_1$,
contradicting the equation for $e_2-i e_3$ since $\ell_r+\delta>0$.
Completeness therefore requires at least three triplet labels and a
separate singlet label. This proves the four-outcome lower bound when the two sides of \eqref{eq:closed-condition} are equal.

With just three triplet labels their rank-one effects would sum to
$I_3$ and hence form an orthogonal measurement. Indeed, the square matrix
of their three defining columns has product with its transpose equal to
$I_3$. The averaged first moments would then commute, so $K=0$.
Under strict inequality in \eqref{eq:closed-condition}, however, $\Delta_0>0$ and
\eqref{eq:real-qubit-pole-commutator} forces $K_{23}>0$ whenever
$K_{12}=K_{13}=0$. This excludes three triplet labels and proves
the five-outcome lower bound.
\end{proof}

\Needspace{11\baselineskip}
\subsubsection{Four outcomes from the diagonal formula}
\label{subsec:real-qubit-diagonal-measurement}

Let $W$ be diagonal and $r>r_*(W)$. Among the positive roots of
$P_{r,W}$, choose a root $k$ minimizing $f_{r,W}(k)$ in
\eqref{eq:real-qubit-algebraic}. Set $a=[\sqrt2(p+qk)]^{-1}$ and
$b=ka$ in the transverse first moment $X_1$ of
\eqref{eq:real-qubit-operators}. In the triplet basis of
\eqref{eq:real-qubit-local-data}, let $Q$ project onto the span
of $(b,0,-a)^{\mathsf T}$, and let $P_+,P_-$ be the spectral
projections of $X_1$ for the eigenvalues $\nu,-\nu$, where
$\nu=\sqrt{a^2+b^2}$. Write $P_t,P_s$ for the triplet and singlet
projections.

For the three projections $(Q_A,Q_B,Q_s)=(P_t-Q,Q,P_s)$, compute
$w_j=\Tr(RQ_j)$ and $d_j=\Tr(T_2Q_j)$ as in
Appendix~\ref{subsec:real-qubit-commuting-evaluation}. The radial
estimates are $z_j=d_j/[w_jG_r(k)]$ for $j\in\{A,B,s\}$.
The two eigenspaces in $P_t-Q$ share the estimate $z_A$ because
$X_2$ is constant on that subspace. They give distinct outcomes
to record their transverse estimates $\nu$ and $-\nu$:
\[
 \begin{array}{c|cccc}
 \text{projection} & P_+ & P_- & Q & P_s\\
 \text{estimate pair} & (\nu,z_A) & (-\nu,z_A) & (0,z_B) & (0,z_s).
 \end{array}
\]

The first moments are $X_1=\nu(P_+-P_-)$ and
$X_2=z_A(P_t-Q)+z_BQ+z_sP_s$, the pair constructed in
Appendix~\ref{subsec:real-qubit-commuting-evaluation}. Their
constraints give local unbiasedness. Since the outcomes are
orthogonal projections, the second moments are $X_1^2,X_2^2$.
Thus the risk is $f_{r,W}(k)$ and attains the optimal weighted risk.

\section{Strict gaps in dimensions four and higher}
\label{app:dimension-four-gap}

Example A and Corollary 1 of Conlon et al.~\cite{ConlonExtended2025}
give a four-dimensional example with a gap above the Nagaoka--Hayashi
bound. We give a direct proof of a gap of infima by establishing a
uniform loss $\Tr(J-F)\ge\delta>0$ of classical Fisher information $F$
relative to the SLD information $J$. We then use this uniform gap to
construct full-rank counterexamples in every dimension at least four.

\subsection{A uniform gap for the rank-three example}

Let $\rho=\operatorname{diag}(1,1,1,0)/3$, and choose the SLDs
\[
L_1=\begin{pmatrix}1&0&0&0\\0&1&0&1\\0&0&-2&0\\0&1&0&0\end{pmatrix},
\qquad
L_2=\begin{pmatrix}0&1&0&0\\1&0&1&0\\0&1&0&-3\\0&0&-3&0\end{pmatrix}.
\]
Set $D_a=(\rho L_a+L_a\rho)/2$. These are precisely the local
data of the cited example, with the free kernel entries of the SLDs
set to zero. They arise from the smooth model obtained by normalizing
$A_\theta\rho A_\theta$, where
$A_\theta=\exp((\theta_1L_1+\theta_2L_2)/2)$: indeed
$\Tr(\rho L_a)=0$. The SLD information matrix is
$J=\operatorname{diag}(7/3,13/3)$, where
$J_{ab}=\operatorname{Re}\Tr(\rho L_a L_b)$. Since $J\succ0$, the
tangents are linearly independent over $\mathbb R$.
For $W=I_2$, the SLD bound is $\Tr(J^{-1})=60/91$.
The pair $X_1=3L_1/7$, $X_2=3L_2/13$ satisfies the affine constraints
of the Nagaoka objective, and $\sqrt\rho[L_1,L_2]\sqrt\rho=0$.
Its objective is $60/91$. Conversely, for any Hermitian pair
satisfying the Nagaoka affine constraints,
$\Tr(D_a X_a)=1$ and Cauchy--Schwarz for the positive semidefinite real bilinear form
$\operatorname{Re}\Tr(\rho A B)$ give
$\Tr(\rho X_a^2)\geq 1/J_{aa}$. The nonnegative commutator term
therefore yields $\Cn(I_2)=60/91$.

We now bound the loss of Fisher information uniformly over finite
measurements. Let $\widetilde M$ be a rank-one spectral refinement of
a finite POVM $M$. For the fine outcomes $xy$ that give the coarse
outcome $x$, write $p_x=\sum_y p_{xy}$ and $d_x=\sum_y d_{xy}$ for
the reference probability and the vector of its derivatives, using
the notation from Appendix~\ref{app:finite-fisher}. For $p_x>0$ and
any real vector $v$, Cauchy--Schwarz gives
\[
 \frac{(v^{\mathsf T}d_x)^2}{p_x}
 \leq \sum_{y:p_{xy}>0}\frac{(v^{\mathsf T}d_{xy})^2}{p_{xy}} .
\]
The omitted fine outcomes have zero derivatives by
Lemma~\ref{lem:tangent-density}. If $p_x=0$, every fine outcome
in that group has zero reference probability and both sides
contribute zero to the information comparison. Summing over $x$
gives $F_M\preceq F_{\widetilde M}$. Hence a uniform lower bound
on $\Tr(J-F_{\widetilde M})$ also bounds $\Tr(J-F_M)$ from below.
Assigning the coarse estimator value at $x$ to each refined outcome
$xy$ preserves local unbiasedness and risk.

In the rank-one calculation, index the refined effects by $x$ and
write them as $m_x|v_x\rangle\langle v_x|$, with $m_x>0$ and
$\|v_x\|=1$. Set $F=F_{\widetilde M}$. For a unit vector
$v$, write $p(v)=\langle v|\rho|v\rangle$, and for $p(v)>0$ define
\[
q_a(v)=\|\sqrt\rho L_a v\|^2-
\frac{(\operatorname{Re}\langle v|\rho L_a|v\rangle)^2}{p(v)}.
\]
Cauchy--Schwarz gives $q_a(v)\geq0$. At $p(v)=0$, the derivative of
the outcome probability is zero, and we set
$q_a(v)=\|\sqrt\rho L_a v\|^2$.
For a rank-one POVM the outcome probability is $m_x p(v_x)$ and
its tangent response is $m_x\operatorname{Re}\langle v_x|\rho L_a|v_x\rangle$.
The classical Fisher matrix $F$ at the reference point sums the products
of these tangent responses divided by the probability over
outcomes of positive probability only. Since
$\sum_x m_x|v_x\rangle\langle v_x|=I_4$, its diagonal information
loss satisfies
\[
\Tr(J-F)=\sum_x m_x\bigl(q_1(v_x)+q_2(v_x)\bigr).
\]
The same Cauchy--Schwarz inequality applied to every real linear
combination of the SLDs gives $F\preceq J$.

Let $P=\operatorname{diag}(1,1,1,0)$ be the support projection of
$\rho$. Suppose $p(v)>0$ and $q_1(v)=q_2(v)=0$. For each $a=1,2$,
the equality conditions for Cauchy--Schwarz and for the bound on
the real part imply $PL_a v=\lambda_a P v$ for some real $\lambda_a$.
Write
$v=(u_1,u_2,u_3,k)^{\mathsf T}$. The first equation gives
\[
(1-\lambda_1)u_1=0,\quad
(1-\lambda_1)u_2+k=0,\quad
(-2-\lambda_1)u_3=0,
\]
and the second gives
\[
u_2=\lambda_2 u_1,\qquad
u_1+u_3=\lambda_2 u_2,\qquad
u_2-3k=\lambda_2 u_3.
\]
If $\lambda_1\ne1$, the $L_1$ equations force $u_1=0$.
Then $u_2=\lambda_2u_1=0$, so $(1-\lambda_1)u_2+k=0$ gives
$k=0$ and $u_1+u_3=\lambda_2u_2$ gives $u_3=0$.
If $\lambda_1=1$, the $L_1$ equations give $k=u_3=0$.
Now $u_2-3k=\lambda_2u_3$ forces $u_2=0$, and hence $u_1=0$.
Both cases contradict $\|v\|=1$. Consequently
$q_1(v)+q_2(v)>0$ on the unit vectors with $p(v)>0$.

We restrict to $p(v)\geq1/6$ to obtain a positive minimum of the
loss on a compact set to which every rank-one POVM assigns
a uniformly positive total weight. On this set the sum of the
two losses is continuous and strictly positive, so its minimum
$\delta$ is positive. For any rank-one POVM,
$\sum_x m_x=4$ and $\sum_x m_x p(v_x)=1$. Outcomes with
$p(v_x)<1/6$ contribute at most $2/3$ to $\sum_xm_xp(v_x)$.
The outcomes with $p(v_x)\ge1/6$ therefore contribute at least $1/3$.
Since $p(v_x)\le1/3$, their total weight $\sum_{x:p(v_x)\ge1/6}m_x$
is at least one. It follows that
$\Tr(J-F)\geq\delta$, uniformly over the number of outcomes.

For a locally unbiased estimator on the refined measurement,
the argument for a fixed POVM in Appendix~\ref{app:finite-fisher} gives
$F\succ0$ and $V\succeq F^{-1}$. Its risk for $W=I_2$ is therefore
at least $\Tr(F^{-1})$.
Put $G=J^{-1/2}FJ^{-1/2}$, so $0\prec G\preceq I_2$.
Applying $t^{-1}-1\geq1-t$ to the spectrum of $G$ and conjugating by
$J^{-1/2}$ yields $F^{-1}-J^{-1}\succeq J^{-1}(J-F)J^{-1}$.
Taking traces and using $J^{-2}\succeq\lambda_{\max}(J)^{-2}I_2$
with $J-F\succeq0$ gives
\[
\Tr(F^{-1})-\Tr(J^{-1})
\geq\Tr\bigl[J^{-1}(J-F)J^{-1}\bigr]
\geq\frac{\delta}{\lambda_{\max}(J)^2}>0.
\]
Equation~\eqref{eq:general-finite-equality} transfers the resulting
strict gap to the infimum over arbitrary measurable outcome spaces.

\subsection{Full-rank counterexamples}
\label{app:full-rank-gap}

For $d\geq4$, let $U:\mathbb C^4\to\mathbb C^d$ be an isometry
and set $\rho_\theta^0=U\rho_\theta U^\dagger$,
$D_a^0=UD_aU^\dagger$, and $X_a^0=UX_aU^\dagger$.
Compressing a POVM $M$ to $U^\dagger M(\cdot)U$ preserves the
reference and tangent measures by cyclicity of the trace.
Conversely, extend an original POVM by adding $I_d-UU^\dagger$
to an outcome after embedding its effects. The added projection has
zero reference probability and zero first derivatives, so the same estimator
retains its mean, response, and risk. Thus the embedded optimal weighted risk
$C_{\rm opt}^0(I_2)$ equals the original one.
The SLD and Nagaoka values stay at $60/91$: the zero extensions
of the SLDs give the same information $J$, and the extended
pair $X_a^0$ attains the SLD lower bound $60/91$ for the Nagaoka objective.

For $0<\varepsilon<1$ let $s=1-\varepsilon$ and define
\[
 \rho_\theta^\varepsilon=s\rho_\theta^0+\varepsilon I_d/d,
 \qquad D_a^\varepsilon=sD_a^0.
\]
The states are full rank and the tangents remain independent.
Denote the optimal weighted risk and the Nagaoka bound for this model by
$C_{\rm opt}^\varepsilon(I_2)$ and $C_{\rm N}^\varepsilon(I_2)$.
We bound the optimal weighted risk from below by transferring each locally
unbiased estimator to the embedded unmixed model. We bound the
Nagaoka value from above by evaluating a rescaled trial pair in
the mixed model.
For the same POVM, let $\mu_0^\varepsilon,\mu_0^0$ be the
reference measures in the two models. Since
$\rho_0^\varepsilon\succeq s\rho_0^0$, we have
$\mu_0^\varepsilon\ge s\mu_0^0$. Thus any locally unbiased estimator
$f$ with finite risk for the mixed model is square integrable under
$\mu_0^0$. Set $\bar f=s(f-\mathbb E_{\mu_0^0}f)$.
It is centered under $\mu_0^0$ and has unit response in the embedded
unmixed model, since the mixed tangent measures are $s$ times those
of the embedded model and each tangent measure has total mass zero.
For $W=I_2$,
the risk of $\bar f$ is bounded by
\[
 s^2\int \|f-\mathbb E_{\mu_0^0}f\|^2\,d\mu_0^0
 \ \leq\ s^2\int \|f\|^2\,d\mu_0^0
 \ \leq\ s\int \|f\|^2\,d\mu_0^\varepsilon .
\]
Taking infima gives $C_{\rm opt}^0(I_2)\le s C_{\rm opt}^\varepsilon(I_2)$.

For the Nagaoka objective in the mixed model, take $X_a^0/s$ as
the trial pair. Its response is unchanged because
$D_a^\varepsilon=sD_a^0$. Its reference mean is zero because
$\Tr(\rho_0^0 X_a^0)=0$ and $\Tr X_a^0=0$. The objective of this
explicit pair tends to $60/91$ by continuity of the matrix square root
and trace norm. Therefore
\[
 \limsup_{\varepsilon\downarrow0} C_{\rm N}^\varepsilon(I_2)
 \ \leq\ 60/91
 \ <\ C_{\rm opt}^0(I_2)
 \ \leq\ \liminf_{\varepsilon\downarrow0} C_{\rm opt}^\varepsilon(I_2).
\]
The strict gap thus holds for all sufficiently small
$\varepsilon>0$ in each $d\geq4$. Together with Theorem~\ref{thm:block}
for dimensions at most three, this proves sharpness of the
dimension threshold within full-rank models.

\section*{Acknowledgments}

The Guangdong Provincial Quantum Science Strategic Initiative supported this work under Grant No.~GDZX2505003.

We acknowledge the use of ReadabilityKit \cite{HayashiReadability2026} in auditing and revising the readability of this manuscript.

\section*{Author contributions}

Generative AI tools were used to assist with drafting and revising parts of the manuscript, and improving the clarity of the exposition. They also assisted with selected mathematical calculations and checks. The research questions, mathematical framework, main results, and proof strategy were developed by the authors. All AI-assisted text and calculations were reviewed and revised where necessary by the authors, who take full responsibility for the contents of this manuscript.

Both authors contributed to the writing and revision of the manuscript and approved the final version.

\end{document}